%% file: main.tex
\documentclass[10pt,letterpaper]{article}
\input{preamble}
\input{macros}
\begin{document}

\thispagestyle{titlepage}
\begingroup
\renewcommand{\thefootnote}{\fnsymbol{footnote}}
\begin{center}
\vspace*{0.8cm}
{\LARGE What Is a Capability Lead Worth? Leadership, Demand,\\[0.3ex] and Releases at the AI Frontier\par}
\vspace{0.8cm}
\begin{tabular}{c@{\hspace{3em}}c}
{\large Yukun Zhang\footnotemark[1]} & {\large Qiqi Xu} \\[0.6ex]
{\normalsize The Chinese University of Hong Kong} & {\normalsize Renmin University of China} \\[0.3ex]
{\small \texttt{215010026@link.cuhk.edu.cn}} & {\small \texttt{xuqiqi\_cam@163.com}}
\end{tabular}\par
\vspace{0.6cm}
{\large November 30, 2026\par}
\end{center}

\vspace{0.9cm}
\begin{center}\textbf{Abstract}\end{center}
\vspace{-0.6em}
\begin{quote}
\setlength{\parindent}{1.5em}\indent\input{sections/abstract}\par
\vspace{0.4em}\noindent\emph{JEL codes:} D43, L13, L86, O31, O33.
\end{quote}
\endgroup
\setcounter{footnote}{0}
\vspace{0.4cm}

\section{Introduction}\label{sec:intro}
\input{sections/intro}
\input{sections/literature}
\input{sections/framework}
\input{sections/data}
\input{sections/frontier}
\input{sections/demand}
\input{sections/escape}
\input{sections/robustness}
\input{sections/conclusion}

\clearpage
\bibliography{references}

\clearpage
\appendix
\setcounter{table}{0}
\setcounter{figure}{0}
\renewcommand{\thetable}{A\arabic{table}}
\renewcommand{\thefigure}{A\arabic{figure}}
\input{sections/appendix}
\input{sections/appendix_results}
\input{sections/calibration}
\end{document}

%% file: preamble.tex
\usepackage[letterpaper,textwidth=6.5in,textheight=9in,headheight=14pt,headsep=18pt,top=1in]{geometry}
\usepackage[T1]{fontenc}
\usepackage{amsmath,amsthm}
\usepackage{newtxtext,newtxmath}
\usepackage{booktabs}
\usepackage{threeparttable}
\usepackage{array}
\usepackage{graphicx}
\usepackage{caption}
\usepackage{setspace}
\usepackage[round]{natbib}
\usepackage{xcolor}
\usepackage{float}
\usepackage{enumitem}
\usepackage{titlesec}
\usepackage{fancyhdr}
\usepackage{etoolbox}
\usepackage{xurl}
\usepackage[hidelinks]{hyperref}
\usepackage{microtype}
\usepackage[above,below,section]{placeins}
\setcitestyle{authoryear,round,citesep={;},aysep={,},yysep={,}}

\fancypagestyle{plain}{\fancyhf{}\fancyhead[C]{\normalsize WORKING PAPER}\fancyfoot[C]{\thepage}%
  }
\fancypagestyle{titlepage}{\fancyhf{}\fancyfoot[C]{\thepage}}
\titleformat{\section}{\Large\bfseries}{\thesection}{1em}{}[{\suppressfloats[t]}]
\pretocmd{\section}{\FloatBarrier}{}{}
\titleformat{\subsection}{\large\bfseries}{\thesubsection}{1em}{}
\titleformat{\subsubsection}{\normalsize\bfseries}{\thesubsubsection}{1em}{}
\titlespacing*{\section}{0pt}{20pt plus 4pt minus 2pt}{10pt plus 2pt}
\titlespacing*{\subsection}{0pt}{14pt plus 3pt minus 2pt}{7pt plus 2pt}
\titlespacing*{\subsubsection}{0pt}{12pt plus 3pt minus 2pt}{6pt plus 2pt}
\titleformat{\paragraph}[runin]{\normalsize\bfseries}{}{0pt}{}
\titlespacing*{\paragraph}{0pt}{6pt plus 2pt minus 1pt}{0.6em}
\setlist{itemsep=2pt,topsep=4pt}

\newcommand{\figpath}{figures}

\newcommand{\belowse}[2]{\begin{tabular}[t]{@{}c@{}}#1\\[-.25em](#2)\end{tabular}}

\ifdefined\ShowSecondRevision
  \usepackage{xeCJK}
  \definecolor{revisionbefore}{HTML}{737373}
  \definecolor{revisionafter}{HTML}{A51F22}

  \newcommand{\secondnotestyle}{\raggedright\color{revisionafter}\footnotesize\setstretch{1.08}}
  
  \newcommand{\secondedit}[3]{\leavevmode\secondgray{#1}\space\secondnote{#3}\secondred{#2}}

  \newcommand{\secondtabnote}[1]{\par\nointerlineskip
    \hbox to\linewidth{\hskip\dimexpr\linewidth+\marginparsep\relax
    \raisebox{.1\baselineskip}[0pt][0pt]{\parbox[b]{\marginparwidth}{\secondnotestyle #1}}\hss}}
  \newcommand{\secondse}[2]{\showsechange{#1}{#2}{#1\ (#2)}}
\else
  \newcommand{\secondedit}[3]{#2}

  \newcommand{\secondtabnote}[1]{}
  \newcommand{\secondse}[2]{\belowse{#1}{#2}}
\fi

%% file: macros.tex
\newcommand{\nRowsRaw}{215,945}
\newcommand{\nDropCaps}{21}
\newcommand{\nIdRecovered}{30,386}

\newcommand{\nCompSegments}{26}
\newcommand{\nCompBreaks}{25}
\newcommand{\nCompBreaksReal}{16}
\newcommand{\nLines}{24}
\newcommand{\nLinesSteps}{24}
\newcommand{\nAdv}{280}
\newcommand{\nCompAdv}{23}

\newcommand{\lagMedian}{4}
\newcommand{\archiveEnd}{15 November 2026}
\newcommand{\archiveEndMonth}{November 2026}
\newcommand{\gSteps}{0.30}
\newcommand{\gChain}{0.85}

\newcommand{\gStepsPct}{35}
\newcommand{\mpMean}{1.5}
\newcommand{\mpMedian}{1.5}
\newcommand{\mpMax}{3.8}
\newcommand{\vuong}{\ensuremath{-}4.05}
\newcommand{\vuongChain}{\ensuremath{-}4.14}
\newcommand{\weibShape}{1.21}
\newcommand{\weibShapeChain}{1.15}

\newcommand{\hill}{2.65}
\newcommand{\hillSe}{0.32}

\newcommand{\topShareMean}{50}
\newcommand{\topShareNull}{54}
\newcommand{\linesTopSig}{3}
\newcommand{\compTopOne}{11}
\newcommand{\compTopOneNull}{16}

\newcommand{\compMeanStep}{0.037}
\newcommand{\compMeanStepPct}{3.8}
\newcommand{\stepExt}{1.01}
\newcommand{\stepInt}{1.00}
\newcommand{\mwP}{0.97}
\newcommand{\cdRate}{4.9}
\newcommand{\cdRateLo}{2.7}
\newcommand{\cdRateHi}{8.3}
\newcommand{\cdTenure}{74}
\newcommand{\cdMedianSpell}{34}
\newcommand{\cdWeib}{1.13}
\newcommand{\cdWeibLo}{0.77}
\newcommand{\cdWeibHi}{1.65}
\newcommand{\cdDisp}{14}

\newcommand{\cdRateAll}{7.1}
\newcommand{\cdSwitches}{20}
\newcommand{\nRebaseSwitches}{6}
\newcommand{\compModelRate}{8.1}
\newcommand{\allRate}{4.4}
\newcommand{\allRateLo}{3.8}
\newcommand{\allRateHi}{5.0}

\newcommand{\allWeib}{0.83}
\newcommand{\allWeibLo}{0.75}
\newcommand{\allWeibHi}{0.92}
\newcommand{\evalRate}{2.5}
\newcommand{\rateTwoFour}{3.9}
\newcommand{\tenTwoFour}{93}
\newcommand{\rateTwoFive}{5.6}
\newcommand{\tenTwoFive}{65}
\newcommand{\rateTwoSix}{9.1}
\newcommand{\tenTwoSix}{40}
\newcommand{\leadOpenAI}{59}
\newcommand{\leadAnthropic}{22}
\newcommand{\leadGoogle}{16}
\newcommand{\leadXAI}{3}
\newcommand{\shIntComp}{48}
\newcommand{\shIntCompLo}{22}
\newcommand{\shIntCompHi}{73}

\newcommand{\shStealChainComp}{46}
\newcommand{\shIntAll}{38}
\newcommand{\shIntAllLo}{30}
\newcommand{\shIntAllHi}{45}
\newcommand{\shExtAll}{54}
\newcommand{\shExtAllLo}{48}
\newcommand{\shExtAllHi}{62}
\newcommand{\shEntAll}{8}
\newcommand{\shEntAllLo}{4}
\newcommand{\shEntAllHi}{12}
\newcommand{\shStealAll}{62}
\newcommand{\shStealChainAll}{62}

\newcommand{\shEntOpen}{36}

\newcommand{\leadSlope}{\ensuremath{-}0.56}
\newcommand{\leadSlopeSe}{0.28}

\newcommand{\nLMpass}{3}
\newcommand{\nLMtests}{25}
\newcommand{\pAdvNeckLead}{9.7}

\newcommand{\nClearLeadWeeks}{46}
\newcommand{\nPanelLW}{2,828}
\newcommand{\muLev}{73}
\newcommand{\muLevLo}{54}
\newcommand{\muLevHi}{89}
\newcommand{\gModel}{0.31}

\newcommand{\cdShareModel}{52}
\newcommand{\cdShareModelLo}{27}
\newcommand{\cdShareModelHi}{85}
\newcommand{\cfNoSteal}{52}
\newcommand{\cfNoStealLo}{17}
\newcommand{\cfNoStealHi}{78}
\newcommand{\cfNoSlack}{17}
\newcommand{\cfNoCatch}{31}
\newcommand{\cfNoCatchMu}{41}
\newcommand{\cfCatchTwo}{9}

\newcommand{\rLeadLev}{4.9}
\newcommand{\rFolLev}{5.5}
\newcommand{\rFolUnlev}{3.4}
\newcommand{\rCatch}{6.8}
\newcommand{\nWeeksUnlev}{46}
\newcommand{\kkShareMean}{62}
\newcommand{\kkShareMedian}{68}
\newcommand{\kkTauZ}{2.2}
\newcommand{\kkZ}{1.8}
\newcommand{\kkTau}{4.6}

\newcommand{\stealEci}{67}
\newcommand{\rateEci}{3.5}

\newcommand{\stealArena}{42}
\newcommand{\rateArena}{2.3}

\newcommand{\stealWebdev}{51}
\newcommand{\rateWebdev}{6.0}

\newcommand{\stealRel}{76}

\newcommand{\weibRel}{0.83}

\newcommand{\stealOrf}{77}

\newcommand{\weibOrf}{1.25}

\newcommand{\stealEarl}{80}

\newcommand{\LMArenaPublishes}{197}
\newcommand{\WebdevPublishes}{108}
\newcommand{\cbIntLo}{44}
\newcommand{\cbIntHi}{49}
\newcommand{\cbAdvLo}{23}
\newcommand{\cbAdvHi}{23}

\newcommand{\nOrMatched}{337}
\newcommand{\gObs}{0.29}
\newcommand{\nVariants}{866}
\newcommand{\nFamilies}{586}

\newcommand{\shStealAllVar}{60}
\newcommand{\shStealCompVar}{49}

\newcommand{\esEvents}{76}
\newcommand{\esFreshShare}{60}
\newcommand{\esFreshShareCtrl}{18}
\newcommand{\esTreated}{129}
\newcommand{\esControl}{1036}
\newcommand{\esLabs}{39}

\newcommand{\esRelBase}{20.8}

\newcommand{\esRelHi}{0.8}
\newcommand{\esRelHiRel}{4}
\newcommand{\esRelPp}{\ensuremath{-}3.2}
\newcommand{\esRelSePp}{2.0}
\newcommand{\esPcRelPp}{\ensuremath{-}3.5}
\newcommand{\esPcRelSePp}{1.9}
\newcommand{\esLeadRel}{\ensuremath{-}3.5}
\newcommand{\esLeadRelSe}{2.8}

\newcommand{\esImpPp}{\ensuremath{-}4.8}
\newcommand{\esImpSePp}{1.0}

\newcommand{\esConPp}{\ensuremath{-}4.8}
\newcommand{\esConSePp}{0.9}

\newcommand{\clStealAllLabLo}{50}
\newcommand{\clStealAllLabHi}{95}
\newcommand{\clStealAllQLo}{49}
\newcommand{\clStealAllQHi}{74}

\newcommand{\gridNoStealLo}{46}
\newcommand{\gridNoStealHi}{52}

\newcommand{\irtFamilies}{520}
\newcommand{\irtEvals}{30}
\newcommand{\irtCorr}{0.96}
\newcommand{\gTheta}{0.98}
\newcommand{\kAll}{0.78}
\newcommand{\kTop}{0.42}
\newcommand{\sdPerLogAll}{1.3}

\newcommand{\kFrontier}{0.29}

\newcommand{\gImpliedFrontier}{0.28}
\newcommand{\nPairs}{20}
\newcommand{\corrStepTheta}{0.36}
\newcommand{\irtAdv}{22}
\newcommand{\irtSteal}{41}
\newcommand{\irtRate}{3.9}

\newcommand{\irtWeib}{1.31}
\newcommand{\irtVuong}{0.04}
\newcommand{\gChainTrend}{2.05}
\newcommand{\orCut}{2026-05-11}
\newcommand{\orD}{4.86}
\newcommand{\orDSe}{1.97}
\newcommand{\orDTen}{63}
\newcommand{\orLead}{\ensuremath{-}0.38}
\newcommand{\orLeadSe}{0.28}

\newcommand{\orGain}{0.00}
\newcommand{\orGainSe}{0.16}
\newcommand{\orGainN}{17}

\newcommand{\orGainR}{0.12}
\newcommand{\orGainRSe}{0.19}
\newcommand{\orGainRHi}{64}
\newcommand{\orGainWOne}{0.12}
\newcommand{\orGainWOneSe}{0.06}
\newcommand{\orCodLead}{0.55}
\newcommand{\orCodLeadSe}{0.39}
\newcommand{\orCodD}{\ensuremath{-}0.64}
\newcommand{\orCodDSe}{1.57}
\newcommand{\aggAdv}{71}
\newcommand{\aggRE}{63}
\newcommand{\aggRESe}{12}
\newcommand{\aggNN}{57}
\newcommand{\aggNNAdv}{67}

\newcommand{\aggNNLadders}{19}

\newcommand{\dwDaily}{88}

\newcommand{\dwUnwDaily}{75}
\newcommand{\dwWSteal}{3.6}
\newcommand{\dwWOwn}{1.1}

\newcommand{\powParSmall}{100}
\newcommand{\powLnSmall}{30}
\newcommand{\powLnLarge}{95}
\newcommand{\powSize}{0}

\newcommand{\irtEarlyCorr}{0.994}
\newcommand{\irtEarlySteal}{79}
\newcommand{\irtBootStealLo}{34}
\newcommand{\irtBootStealHi}{70}
\newcommand{\irtBootSdLo}{2.6}
\newcommand{\irtBootSdHi}{4.5}
\newcommand{\irtBootWeibLo}{0.92}
\newcommand{\irtBootGLo}{0.80}
\newcommand{\irtBootGHi}{1.17}
\newcommand{\irtEarlySd}{3.1}
\newcommand{\entAltOpen}{47}
\newcommand{\entAltComp}{10}
\newcommand{\irrSix}{2.0}
\newcommand{\irrSixLo}{1.3}
\newcommand{\irrSixHi}{3.0}
\newcommand{\irrSixCont}{2.5}

\newcommand{\orDCtrl}{3.95}
\newcommand{\orDCtrlSe}{2.05}
\newcommand{\specN}{48}
\newcommand{\specMin}{56}
\newcommand{\specMax}{72}
\newcommand{\specMed}{62}
\newcommand{\specRank}{22}
\newcommand{\specEvN}{60}
\newcommand{\specEvNeg}{58}
\newcommand{\specEvSigPos}{none}
\newcommand{\specEvHiTwo}{6}

\newcommand{\tierTop}{55}

\newcommand{\tierTopLo}{43}
\newcommand{\tierTopHi}{95}

\newcommand{\tierStrat}{86}

\newcommand{\tierStratLo}{79}
\newcommand{\tierStratHi}{97}

\newcommand{\tierComp}{52}

\newcommand{\tierDim}{81}

\newcommand{\contB}{\ensuremath{-}0.6}
\newcommand{\contSe}{1.8}

\newcommand{\labsB}{\ensuremath{-}0.5}
\newcommand{\labsSe}{2.5}

\newcommand{\tierGapLabs}{22.1}
\newcommand{\rivTop}{1.1}
\newcommand{\rivStrat}{1.1}

\newcommand{\daltMin}{78}
\newcommand{\daltMax}{90}

\newcommand{\famAuditN}{100}
\newcommand{\famCorrect}{94}
\newcommand{\famPreview}{4}
\newcommand{\famAmbig}{1}
\newcommand{\famError}{1}
\newcommand{\vbRename}{9}
\newcommand{\vbRebase}{10}
\newcommand{\vbMinor}{6}
\newcommand{\vbDoc}{6}
\newcommand{\lagTwoFour}{15}
\newcommand{\lagTwoSix}{2}
\newcommand{\lagRival}{1}
\newcommand{\lagOwn}{2}

\newcommand{\newEvYoung}{61}
\newcommand{\newEvOld}{56}

\newcommand{\newEvB}{14.5}
\newcommand{\newEvSe}{12.3}
\newcommand{\plRelReal}{\ensuremath{-}3.2}

\newcommand{\plRel}{\ensuremath{-}3.6}

\newcommand{\plRelP}{0.51}
\newcommand{\plImpReal}{\ensuremath{-}4.8}

\newcommand{\plImp}{\ensuremath{-}5.4}

\newcommand{\plImpP}{0.62}
\newcommand{\plConReal}{\ensuremath{-}4.8}

\newcommand{\plCon}{\ensuremath{-}2.9}
\newcommand{\plConSe}{0.9}

\newcommand{\plConP}{0.03}
\newcommand{\plWeeks}{435}

\newcommand{\plSelTreat}{65}
\newcommand{\plSelCtrl}{18}
\newcommand{\plDraws}{200}
\newcommand{\foRel}{\ensuremath{-}0.7}
\newcommand{\foRelSe}{1.1}
\newcommand{\foRelBase}{10}

\newcommand{\foNeck}{2.7}
\newcommand{\foNeckSe}{3.0}
\newcommand{\foAdv}{\ensuremath{-}16.7}
\newcommand{\foAdvSe}{3.3}
\newcommand{\foAdvBase}{18}

\newcommand{\coClearPc}{\ensuremath{-}4.6}
\newcommand{\coClearPcSe}{1.1}

\newcommand{\coRecentClear}{65}
\newcommand{\coRecentNeck}{68}
\newcommand{\kapLam}{0.18}

\newcommand{\respSmooth}{0.8}
\newcommand{\coastRatio}{8}
\newcommand{\kapLamHi}{0.65}
\newcommand{\respHi}{11}
\newcommand{\coastHi}{58}
\newcommand{\budLowAdv}{17}
\newcommand{\budLowRival}{51}

\newcommand{\budLowWeib}{1.25}
\newcommand{\budLowVuong}{\ensuremath{-}4.34}
\newcommand{\budNonRAdv}{10}
\newcommand{\budNonRRival}{83}

\newcommand{\budCwBestRival}{55}
\newcommand{\budCwBestRate}{6.3}

\newcommand{\budCwCapRival}{92}
\newcommand{\budCwCapRate}{10.1}

\newcommand{\budSurvive}{61}
\newcommand{\budCostCaps}{441}
\newcommand{\budCostFrom}{April 2025}
\newcommand{\binRivalLo}{82}
\newcommand{\binRivalHi}{92}
\newcommand{\binTopRival}{72}
\newcommand{\partComp}{64}
\newcommand{\partOpen}{4}
\newcommand{\partBinLo}{15}
\newcommand{\partBinHi}{37}

\newcommand{\irrNoBrk}{0.50}
\newcommand{\irrNoBrkLo}{0.24}
\newcommand{\irrNoBrkHi}{1.04}
\newcommand{\irrNoBrkN}{97}
\newcommand{\irrArr}{1.66}
\newcommand{\irrArrLo}{0.68}
\newcommand{\irrArrHi}{4.03}
\newcommand{\nSpells}{257}
\newcommand{\thRivTwoFive}{6.0}
\newcommand{\thRivTwoSix}{5.7}
\newcommand{\orGainHi}{36}
\newcommand{\orLeadHi}{17}

\newcommand{\pcReal}{\ensuremath{-}1.4}
\newcommand{\pcRealSe}{0.8}

\newcommand{\pcPl}{\ensuremath{-}0.4}
\newcommand{\pcPlSe}{0.6}

\newcommand{\pcLead}{\ensuremath{-}0.8}
\newcommand{\pcLeadSe}{1.6}

\newcommand{\pcBase}{3.3}

\newcommand{\tierPerm}{0.008}

\newcommand{\tierWcb}{0.14}

\newcommand{\thrAdv}{4.7}
\newcommand{\thrAdvSe}{2.0}

\newcommand{\hbNearAdv}{\ensuremath{-}2.2}
\newcommand{\hbNearAdvSe}{1.6}
\newcommand{\hbNearRel}{\ensuremath{-}1.1}
\newcommand{\hbNearRelSe}{3.8}

\newcommand{\hbBase}{5.0}
\newcommand{\hbNNear}{42}
\newcommand{\hbNNone}{294}

\newcommand{\hbGridLo}{\ensuremath{-}3.1}
\newcommand{\hbGridHi}{\ensuremath{-}0.7}
\newcommand{\hbCross}{9.3}
\newcommand{\hbCrossSe}{3.9}

\newcommand{\hbCrossAdvThr}{5}
\newcommand{\hbCrossEp}{3}
\newcommand{\hbStockN}{15}
\newcommand{\hbStockRel}{3.9}
\newcommand{\hbStockRelSe}{3.4}

\newcommand{\rbRebases}{14}
\newcommand{\rbGainN}{6}
\newcommand{\rbLoseN}{7}

\newcommand{\rbSwitchMaxDd}{0.009}
\newcommand{\rbGain}{\ensuremath{-}0.09}
\newcommand{\rbGainSe}{0.15}

\newcommand{\rbGainLo}{\ensuremath{-}0.38}
\newcommand{\rbGainHi}{0.21}

\newcommand{\rbGainHiPct}{23}

\newcommand{\efEvents}{76}

\newcommand{\efTreatedLabs}{16}
\newcommand{\wcbRel}{0.19}
\newcommand{\winFourRel}{\ensuremath{-}3.8}
\newcommand{\winTwelveRel}{\ensuremath{-}3.5}
\newcommand{\wcbImp}{0.01}

\newcommand{\quietN}{59}
\newcommand{\quietRel}{\ensuremath{-}5.2}

\newcommand{\pcMde}{2.3}
\newcommand{\pcMdeRel}{70}

\newcommand{\dimRatio}{4.2}
\newcommand{\dimShare}{67}
\newcommand{\driftEvals}{20}
\newcommand{\driftCorr}{0.86}
\newcommand{\driftMed}{0.09}
\newcommand{\covAdv}{91}
\newcommand{\covFam}{96}
\newcommand{\rbEvPos}{2}
\newcommand{\rbEvN}{6}

\newcommand{\rbLooLo}{\ensuremath{-}0.22}
\newcommand{\rbLooHi}{\ensuremath{-}0.01}
\newcommand{\rbPlLo}{\ensuremath{-}0.74}
\newcommand{\rbPlHi}{0.24}
\newcommand{\ArRank}{\ensuremath{-}0.062}
\newcommand{\ArRankSe}{0.022}
\newcommand{\ArRankP}{0.08}
\newcommand{\ArRankN}{76}
\newcommand{\ArRankNe}{\ensuremath{-}0.092}
\newcommand{\ArRankNeSe}{0.058}

\newcommand{\ArGainN}{2}
\newcommand{\arWeeks}{88}

\newcommand{\rampLead}{\ensuremath{-}0.064}
\newcommand{\rampLeadSe}{0.071}

\newcommand{\evN}{120}
\newcommand{\evLadders}{2.3}
\newcommand{\evWeib}{1.21}
\newcommand{\evVuong}{\ensuremath{-}1.92}
\newcommand{\evWeibLo}{1.05}
\newcommand{\evWeibHi}{1.41}
\newcommand{\fbFam}{314}
\newcommand{\fbAdv}{5}
\newcommand{\fbRival}{67}
\newcommand{\fbRate}{2.2}
\newcommand{\fbWeib}{0.97}
\newcommand{\agrText}{62}
\newcommand{\agrTextExp}{34}
\newcommand{\agrTextConf}{64}
\newcommand{\agrTextCh}{14}
\newcommand{\agrEci}{63}
\newcommand{\agrEciExp}{49}
\newcommand{\agrEciConf}{79}

\newcommand{\agrWeb}{27}
\newcommand{\agrWebExp}{29}

\newcommand{\tlTopAdv}{94}
\newcommand{\tlStratAdv}{41}

\newcommand{\tlStratRivTop}{78}

\newcommand{\plClImp}{\ensuremath{-}8.6}
\newcommand{\plClImpSe}{1.0}
\newcommand{\plClCon}{\ensuremath{-}6.5}
\newcommand{\plClConSe}{1.2}
\newcommand{\plClWeeks}{96}
\newcommand{\coClearNb}{\ensuremath{-}7.0}

\newcommand{\coBrkClear}{62}
\newcommand{\coBrkAll}{66}
\newcommand{\neckLead}{1.6}
\newcommand{\neckLeadSe}{2.1}
\newcommand{\esDynN}{51}
\newcommand{\esDynNeg}{46}
\newcommand{\esDynSigPos}{0}

%% file: sections/abstract.tex
Is a capability lead at the AI frontier worth anything? We build daily capability ladders from Internet Archive captures of the Artificial Analysis leaderboards (2024--2026) and link them to OpenRouter token shares, LMArena ratings and Ramp data on business adoption. Leads are small and short-lived: a typical advance is worth six weeks of trend progress, steps show no heavy tails, and the leading lab changes about five times a year. A lab's OpenRouter share rises as its best model nears the frontier, but we find no additional premium for first place, including when re-scorings move first place without changing the models. The most precise designs rule out a premium above roughly one quarter, though not a modest one. Labs that lose the lead do not bring forward their public releases in the following four months. Read through a step-by-step model, the evidence is consistent with demand that responds smoothly to quality, which leaves little room for an escape-competition motive.

%% file: sections/intro.tex
Frontier AI is often described as a race. Labs release models in quick succession, benchmark leaderboards change hands every few weeks, and much of the public discussion of the industry assumes that being first matters: that the lab at the top of the leaderboard takes the market, and that a lab that falls behind must race to regain the lead. Quality-ladder models of growth formalize this logic. In \citet{GrossmanHelpman1991} and \citet{AghionHowitt1992}, the producer of the best product takes the market until the next innovation displaces it, and in the step-by-step models of \citet{AHHV2001} and \citet{ABBGH2005}, the rents from a lead drive firms to escape competition. This paper asks whether a capability lead at the AI frontier is in fact worth anything, in demand and in the behavior of the labs that hold or lose it.

Answering the question requires measuring the lead first. Artificial Analysis (AA) runs a fixed battery of evaluations on every major language model, publishes a composite Intelligence Index, and has been captured almost daily by the Internet Archive since January 2024. We build capability ladders from these archives, measuring every step on the index version in force on the day it occurs, merging the \nVariants{} reasoning-effort and serving variants into \nFamilies{} model families, and checking the result against independent measures: the lab leading the AA composite is the LMArena text leader on \agrText{} percent of days and the Epoch Capabilities Index leader on \agrEci{} percent, against \agrTextExp{} percent and \agrEciExp{} percent if the leaders were unrelated. The resulting frontier is a frontier of capability on AA's evaluations, not of market share, and the paper keeps the two apart: a lab overtaking the leader is a \emph{rival advance}, and whether it reallocates demand is a question, not a definition.

The frontier has three features that frame the main question. Steps are small: there is no evidence of heavy tails in the step distribution, and a typical advance on the composite is worth \mpMean{} months of trend progress. The leading lab changes often, \cdRate{} times a year on the composite, with a hazard that does not rise with tenure. And rivals supply most frontier progress where many labs compete, \tierStrat{} percent on the open-weight and price-tier sub-frontiers, while on the top frontier own improvements and rival advances matter about equally. A lead at the AI frontier is thus small and short-lived.

The main results concern what such a lead is worth. We separate three objects: the association between capability position and demand, the effect of first place on demand, and the response of rivals' public release behavior to losing the lead.

\emph{First, demand follows capability position gradually, and no design finds a premium for first place.} On OpenRouter, a lab's token share rises as its best model nears the frontier. For first place, the cleanest variation comes from changes in leaderboards that leave the models unchanged. When AA re-bases its index, it re-scores existing models, and first place sometimes passes between labs on differences of a hundredth of a log point; gaining first place this way changes a lab's OpenRouter share by \rbGain{} log points (95 percent confidence interval \rbGainLo{} to \rbGainHi{}). When LMArena re-estimates its ratings, ranks among an unchanged set of models move, and better ranks do not raise OpenRouter share. Holding the lead adds nothing in the panel, taking it with a new model does not detectably raise share, and enterprise adoption on Ramp does not rise after a vendor leads. The most precise designs exclude a large premium, but none delivers a precise zero: the re-base design rests on a handful of switches among two or three labs, and a modest premium cannot be ruled out.

\emph{Second, labs do not race to regain a lost lead, at least in their public releases.} In a stacked event study that treats rival overtakes as shocks to a lab's position, neither neck-and-neck labs nor displaced leaders list models more often afterwards; their release activity falls, and the same decline appears in placebo weeks in which nobody overtakes anybody, so it reflects product cycles. Overtaken labs do not detectably cut list prices, although that test has little power. Only \efTreatedLabs{} distinct labs are ever treated, and the inference accounts for that.

A step-by-step model with logit demand organizes these results. With one parameter for how sharply demand responds to quality, it nests the textbook ladder, in which first place takes the market and an overtaken lab races back, and a smooth case, in which the lead carries little extra reward and position matters little for incentives. The evidence places the AI frontier in the smooth case. What the model does not explain is that leaders far ahead rarely move the frontier at all; strategic release timing would explain it, but the evidence for it rests on a few episodes.

The paper contributes to the measurement of creative destruction, to the evidence on competition and innovation, to the study of how rankings move demand, to the economics of AI markets and to the study of AI benchmarks; Section~\ref{sec:lit} discusses these literatures. Its closest relatives are \citet{GHK2019}, who infer creative destruction from employment data, \citet{ABBGH2005}, who test escape competition across industries, and \citet{DFT2026}, who document turnover and differentiation in AI usage.

Section~\ref{sec:lit} reviews the literature, Section~\ref{sec:framework} sets out the framework and the model, Section~\ref{sec:data} the data, and Section~\ref{sec:frontier} the facts about the frontier. Section~\ref{sec:demand} asks whether the lead is worth demand and Section~\ref{sec:escape} whether labs respond to losing it. Section~\ref{sec:robust} summarizes robustness and limits, and Section~\ref{sec:concl} concludes.

%% file: sections/literature.tex
\section{Related Literature}\label{sec:lit}

The paper speaks to five literatures: the measurement of creative destruction, the theory and evidence on competition and innovation, the effect of rankings and quality disclosure on demand, the economics of AI markets, and the study of AI benchmarks.

\paragraph{Creative destruction and its measurement.} Quality-ladder models make growth the outcome of a sequence of innovations, each displacing the incumbent producer \citep{GrossmanHelpman1991,AghionHowitt1992}. \citet{KletteKortum2004} add incumbents that improve their own products, and \citet{AAH2014} survey what the Schumpeterian framework has learned. Because the frontier itself is rarely observed, the empirical literature recovers its parameters indirectly. \citet{LentzMortensen2008} and \citet{AAABK2018} estimate innovation and reallocation from firm dynamics, \citet{AkcigitKerr2018} from patents, and \citet{GHK2019} from the job creation and destruction of incumbents and entrants, concluding that most U.S.\ growth comes from incumbents improving their own products. \citet{KPSS2017} measure the private value of innovations from stock returns and trace how they reallocate resources across firms, and \citet{KKLP2026} build firm-level measures of displacement from the text of annual reports. \citet{AkcigitAtes2021} use the framework to interpret declining business dynamism, and \citet{BJVW2020} document that the research effort needed to sustain a given rate of progress has risen. Relative to this work, the paper observes the technological counterparts of steps and displacement directly, in one industry and at daily frequency, and it tests rather than assumes that technological displacement reallocates demand. At the AI frontier that link turns out to be weak, which is a reason for caution in mapping technology-based measures of creative destruction into market outcomes.

\paragraph{Competition, innovation and races.} Whether a leader or a challenger innovates more depends on how much the leader stands to lose. The replacement effect of \citet{Arrow1962} and the analyses of \citet{GilbertNewbery1982} and \citet{Reinganum1983} show how an incumbent's existing rents can either blunt or sharpen its incentive to innovate, and the patent-race models of \citet{FGST1983} and \citet{HarrisVickers1987} show how leads and lags shape effort in a race. The step-by-step models of \citet{AHHV2001} and \citet{ABBGH2005} combine these forces into the escape-competition effect, tested across industries by \citet{ABBGH2005} and revisited by \citet{Hashmi2013}. Industry studies estimate the same forces structurally: \citet{GoettlerGordon2011} study innovation in the duopoly between Intel and AMD, \citet{Igami2017} attributes incumbents' delay in hard disk drives to the cannibalization of their own products, and \citet{CockburnHenderson1994} study races in drug discovery. This paper tests the step-by-step micro-foundation with weekly data inside one fast-moving industry, using rival overtakes as shocks, and ties the strength of the escape motive to a measurable feature of demand: how sharply demand responds to a step in quality.

\paragraph{Rankings, quality disclosure and demand.} A capability leaderboard is a form of quality disclosure, and the value of first place is a question about how consumers respond to it \citep{DranoveJin2010}. Disclosure can move demand substantially: restaurant hygiene grade cards shifted demand toward better-graded restaurants \citep{JinLeslie2003}, hospitals that rise in the U.S.\ News rankings attract more patients \citep{Pope2009}, colleges receive more applications after a one-place improvement in the U.S.\ News rankings \citep{LucaSmith2013}, and restaurants whose Yelp rating is rounded up by half a star sell out more often \citep{AndersonMagruder2012}. These studies use rank changes or rounding that are close to arbitrary, the same logic as the leaderboard re-scorings used here. For AI models, the analogous changes do not detectably move demand on OpenRouter. The demand side builds on discrete-choice models of differentiated products \citep{Berry1994,BLP1995}, in which demand responds to quality smoothly rather than jumping to the best product.

\paragraph{The economics of AI markets.} \citet{Demirer2025} and \citet{DFT2026} document, with OpenRouter and Azure usage, rapid entry, falling prices, frequent turnover among the most-used models and creators, and horizontal and vertical differentiation, with no single model dominant across uses. \citet{KorinekVipra2025} argue that scale economies and the fixed cost of pre-training could push the market for foundation models toward concentration. \citet{Gundlach2025} measure the falling price of a given level of benchmark performance, and \citet{Ho2024} measure algorithmic progress in language models. This paper complements the usage-based evidence by measuring turnover on the capability frontier, and it speaks to the concentration debate by asking whether a capability lead confers a demand advantage or prompts a competitive response. In the period studied, it did neither detectably.

\paragraph{AI benchmarks.} Research on AI evaluation studies how benchmarks are designed and how they approach saturation, how human preferences are measured, and how selective testing and submission can shape leaderboard ranks \citep{MartinezPlumed2021,Ott2022,Chiang2024,Singh2025}. We use two sources of rank changes, the arrival of a new model and the public re-scoring of models already listed, to examine how user demand, public model listings and list prices respond after rankings shift.

%% file: sections/framework.tex
\section{Framework}\label{sec:framework}

\paragraph{Ladders, steps and leaders.} A ladder $\ell$ is a capability scale $y$ on which models $m$ arrive at dates $t_m$ and belong to labs $j(m)$. The frontier is the best score available before $t$, $F_\ell(t^-) = \max_{m:\, t_m < t} y_m$, and an \emph{advance} occurs at $t_m$ when $y_m > F_\ell(t_m^-)$, with step $\Delta_m = y_m - F_\ell(t_m^-)$. The leader at $t$ is the lab of the model attaining $F_\ell(t)$. In the quality-ladder models of \citet{GrossmanHelpman1991} and \citet{AghionHowitt1992}, $y$ is log quality, innovations arrive at a Poisson rate $\tau$, and frontier growth is $g = \tau\,\mathbb{E}[\Delta]$. \citet{KletteKortum2004} and \citet{AkcigitKerr2018} add improvements by the incumbent, so that
\begin{equation}\label{eq:kk}
g_\ell = z_\ell\, \mathbb{E}[\Delta \mid \text{own}] + \tau_\ell\, \mathbb{E}[\Delta \mid \text{rival}],
\end{equation}
where $z$ is the arrival rate of improvements by the current leader and $\tau$ that of advances by other labs. We call an advance \emph{internal} if the arriving model's lab already leads, \emph{external} if an established rival takes the lead and \emph{entrant} if a lab less than a year old takes it; external and entrant advances are \emph{rival advances}.

\paragraph{Capability is not market share.} In growth models a rival advance transfers a product market: the producer of the best good takes the sales, so the rival share of~\eqref{eq:kk} is the creative-destruction share of growth. On a leaderboard, a rival advance transfers only the top score. Whether demand follows is the question of Section~\ref{sec:demand}, and we treat the correspondence between rival advances and market reallocation as a hypothesis to be tested rather than as a definition.

\subsection{A Step-by-Step Model with Smooth Demand}\label{sec:model}

The step-by-step models of \citet{AHHV2001} and \citet{ABBGH2005} explain how the incentive to innovate depends on a firm's lead. Neck-and-neck firms innovate to escape competition, because a step ahead earns rents that a tie does not. That escape motive rests on profits jumping when a firm moves from a tie to a lead. We use a minimal version of the model, with one parameter for how sharply demand responds to quality, as a framework that organizes the empirical results. It is not estimated structurally.

Two labs have log qualities $q_1$ and $q_2$, and lab $j$'s position is $d_j = q_j - q_{-j}$. Users differ in which lab best fits their tasks or existing workflows, even at the same benchmark quality. In a standard random-utility model, conditional on using one of the two labs, utility from lab $j$ is $\kappa q_j+\varepsilon_j$, with independent type-I extreme value shocks of unit scale. This gives lab $j$ a logit share $s(d_j)=1/(1+e^{-\kappa d_j})$, with $\kappa\ge0$ \citep{Berry1994}. The specification lets a given quality gap shift demand gradually at finite $\kappa$ and gives winner-take-all shares away from a tie as $\kappa$ tends to infinity. The lab earns flow profit $\pi\, s(d_j)$ and chooses the Poisson rate $x$ of a one-step improvement of size $\lambda$ at cost $c x^2/2$. Abstracting from continuation values, the incentive is the flow gain from one step,
\begin{equation}\label{eq:incentive}
x(d) = \frac{\pi}{c}\, G(d), \qquad G(d) = s(d+\lambda) - s(d),
\end{equation}
which is symmetric around $d = -\lambda/2$ and falls with the distance from that point (Appendix~\ref{app:model}). Table~\ref{tab:model} lists what the model assumes, what it predicts and what the data can identify. Under winner-take-all demand ($\kappa\to\infty$) a lab that has just been overtaken has the full incentive to regain the lead, and a leader none; as $\kappa\lambda\to 0$, position hardly matters for incentives.

\begin{table}[tbp]\centering\footnotesize
\begin{tabular}{p{0.3\textwidth}p{0.32\textwidth}p{0.3\textwidth}}
\toprule
\textbf{Prediction} & \textbf{Holds if} & \textbf{Evidence in this paper} \\
\midrule
(i) Followers' incentive at least the leader's & any $\kappa>0$ & Rival share above one half where many labs compete; similar per-lab hazards near the top (Sections~\ref{sec:destruction}, \ref{sec:escape}) \\
(ii) Leaders coast & strongly only if $\kappa\lambda$ is large & Strong coasting on the composite, not explained (Section~\ref{sec:escape}) \\
(iii) An overtaken leader accelerates & only if $\kappa\lambda$ is large & No release or price response (Section~\ref{sec:escape}) \\
(iv) First place carries a demand premium & only if $\kappa=\infty$ & No premium in any design; the most precise designs exclude large premiums, not modest ones (Section~\ref{sec:demand}) \\
\midrule
\multicolumn{3}{p{0.95\textwidth}}{\emph{Assumptions:} two labs; logit demand; myopic incentives without continuation values; no release timing. \emph{Identified by the data:} the reduced-form response of OpenRouter demand to position and to first place, and the response of releases and prices to overtakes. \emph{Not identified:} $\kappa$ itself, research effort, and the dynamic value of a lead.}\\
\bottomrule
\end{tabular}
\caption{The model: assumptions, predictions and what the data identify.}\label{tab:model}
\end{table}

\paragraph{Magnitudes.} To gauge magnitudes, suppose the within-lab slope of log OpenRouter share in position (\orD{}, Section~\ref{sec:demand}) equals the logit's $\kappa(1-s)$. With the mean composite step $\lambda=\compMeanStep$, this gives $\kappa\lambda\approx\kapLam$, and being overtaken would raise a leader's incentive by \respSmooth{} percent. The mapping relies on the functional form, on market shares and on reading an association as a demand response, so we treat it as a sensitivity calculation: even at a generous upper bound ($\kappa\lambda\approx\kapLamHi$) the response is \respHi{} percent, while the coasting prediction is sensitive, ranging from \coastRatio{} percent to \coastHi{} percent at a lead of 0.10 (Appendix~\ref{app:model}). Appendix~\ref{sec:calib} embeds the measured rates in a two-state version of the model for growth accounting.

%% file: sections/data.tex
\section{Data and the Construction of Ladders}\label{sec:data}

\subsection{The Artificial Analysis Archive}

Artificial Analysis evaluates language models from all major developers with a fixed battery of tests, run by AA itself under common settings, and aggregates them into an Intelligence Index \citep{AA2026}. Its leaderboards also report sub-indices for coding, mathematics and agentic work, the component evaluation scores, prices and speeds, and model metadata (developer, release date, open or closed weights). We use daily captures of the AA model pages in the Internet Archive from 16 January 2024 to \archiveEnd{}. The parsed archive has \nRowsRaw{} model--capture rows. We drop \nDropCaps{} captures that a parser check flags as partial (pages that loaded only a subset of models). Captures from 10 September 2026 onward carry no internal model identifier, so we recover it from the model's URL slug, which identifies the same model in earlier captures; \nIdRecovered{} rows are recovered this way. We also exclude index values that AA marks as estimated rather than measured. A monthly model-by-month panel built from the same archive harmonizes component-evaluation columns whose names changed over time; we use it for the Agentic Index, the component evaluations and the Arena Elo field.

The composite is a proxy for broad benchmark capability among the text models AA evaluates. It combines performance on several types of tasks, including coding, scientific reasoning, knowledge and tool use, and models within a version face a common evaluation protocol. On overlapping days the AA composite names the same leading lab as LMArena text on \agrText{} percent of days and as the Epoch Capabilities Index on \agrEci{} percent, compared with \agrTextExp{} and \agrEciExp{} percent under independent draws from their observed leadership frequencies. The Arena comparison relies on user preferences, whereas the Epoch index can share assessments with AA, and agreement for coding-specific rankings is weaker (Section~\ref{sec:robust}). Together, this evidence supports using the composite to compare a broad range of benchmark performance, though the extent to which the scores predict performance on unfamiliar tasks remains uncertain.

Public test questions or solutions can enter training data, and developers can tune models for a known benchmark without seeing the exact questions; in either case, higher scores can overstate improvement on new tasks \citep{Choi2025Leakage}. AA has incorporated private tests and held-out material, reporting a weight of 40 percent for such evaluations at the launch of v4.2 and 60 percent at the launch of v5 \citep{AAvFourTwo,AAvFive}, figures that apply to those versions. Because we cannot observe overlap with training data, uniform test conditions and the inclusion of held-out material still leave uncertainty about how much measured progress generalizes.

\subsection{Model Families}

AA lists many models in several reasoning-effort or serving variants, for example ``Claude Opus 5.5 (Adaptive Reasoning, Max Effort)'' next to the High and Medium settings, or ``o3-mini (High)'' next to o3-mini. Variants of one release are often listed days apart. If each variant were a separate model, a later-listed high-effort variant would register as an innovation, usually an ``own improvement'' by the same lab. We therefore merge variants into model families: parenthetical qualifiers that name an effort level, a reasoning mode or a fallback setting are dropped from the name, while qualifiers that mark separate releases (such as ``Mar' 25'') are kept. This turns \nVariants{} variants into \nFamilies{} families. A family's score in a capture is the score of its best variant, and the family arrives on the first day any of its variants has a measured score. Appendix Table~\ref{tab:units} compares the main results with the variant-level analysis.

\subsection{Index Versions and Chaining}

AA re-bases its index when it adds or retires evaluations. In the archive this shows up in two ways: changes in the name of the index field, and discontinuous moves in the scores of models that are present on both sides of a date. We flag a new version when the field name changes or when at least five models have scores in both captures, the absolute median change in their log scores exceeds 0.01 log points (roughly 1 percent), and more than half move by more than 0.005 log points in absolute value (Appendix~\ref{app:construction}). For the composite this yields \nCompSegments{} versions separated by \nCompBreaks{} breaks, \nCompBreaksReal{} of which shift levels, including the re-bases of 16 February 2025, 5 August 2025, 4 September 2025, 7 January 2026, 16 June 2026, 5 September 2026, 8 September 2026 and 29 October 2026. The other breaks are pure field renamings. Within a version, a model's score is the median of its captures.

Every step in the paper is measured inside one version. On each arrival day, the frontier before the arrival is computed from the scores of earlier models \emph{on the version in force that day}, so an advance compares the new model with its predecessors on the same instrument. A re-base can re-order existing models, but it cannot create a step. Adjacent versions are linked by a mean--sigma map estimated on the models they share. The map is used only when a previously arrived model has no score on the current version (one composite advance), and to re-express steps on the latest version's scale for robustness. Appendix~\ref{app:more} bootstraps the chaining error by resampling the overlap models in every link.

The 0.01 cutoff screens for broad score changes among already-listed models, which are more consistent with a scoring update than with the arrival of a better model. The six dated releases matched in Appendix Table~\ref{tab:versions} have absolute median shifts of 0.017 to 0.614 log points, including the v4.1.1 adjustment at 0.017 and the v5.0 re-base at 0.390; these matches check the rule against known updates. Estimating a false-positive rate or choosing a cutoff statistically would require the distribution of changes across all adjacent captures, including those that the rule did not flag.

\subsection{Ladders}

Table~\ref{tab:ladders} lists the \nLines{} ladders. The composite (Intelligence Index, in logs) is the headline ladder. Sub-frontiers add independent observations of the same competitive process: the Coding and Math indices (daily, logs) and the Agentic Index (monthly, logs); the composite restricted to open-weights and closed-weights models; four price tiers that restrict the composite to models whose blended price in their first month on AA is at most \$0.25, \$1, \$4 or \$16 per million tokens, so that an advance in a tier is an outward shift of the price--quality frontier at that price; thirteen component evaluations, measured in logits of accuracy; and the Arena Elo field that AA reported until late 2025. The closed-weights ladder coincides with the composite, because every composite leader has been a closed-weights model, so we report it but check that pooled results do not depend on it.

A model arrives on a ladder on the first day it is listed on AA, or, for evaluations introduced later, the first month in which the evaluation is reported. The median family is listed \lagMedian{} days after its official release date. For \nOrMatched{} families matched to OpenRouter through an AA--OpenRouter name crosswalk, the first AA listing and the end of the family's first week of OpenRouter usage are a median of 2 days apart, so AA and OpenRouter typically pick up a new model within the same week. Section~\ref{sec:robust} re-times arrivals by these external dates. Developers are harmonized across naming changes (for example, xAI and SpaceXAI). A lab is an \emph{entrant} if its first model release or AA listing is less than 365 days before the advance; labs present in the first capture are treated as established.

\input{\tabpath/tab_ladders}

\begin{figure}[tbp]\centering
\includegraphics[width=\textwidth]{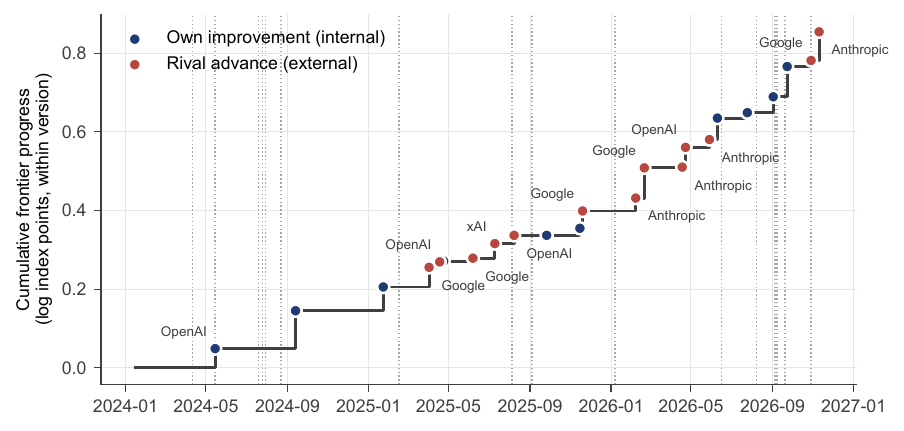}
\caption[The composite quality ladder]{The composite quality ladder. {\small Cumulative sum of frontier steps on the AA Intelligence Index, each measured in log index points on the index version in force on its arrival day. Markers are advances, labeled by the lab of the arriving model; blue marks own improvements by the incumbent leader, red rival advances. Dotted vertical lines are index re-bases, which change no step by construction. Because the index is compressed at the top (Section~\ref{sec:irt}), summing log steps across versions understates capability growth; Appendix Figure~\ref{fig:irt} shows the frontier on a chaining-free scale.}}\label{fig:ladder}
\end{figure}

Figure~\ref{fig:ladder} shows the composite ladder. The \nCompAdv{} advances lift the frontier by \gSteps{} log points per year within versions, about \gStepsPct{} percent a year on the instrument in force at the time. Appendix Table~\ref{tab:events} lists them. The frontier has passed between OpenAI, Google, xAI and Anthropic. OpenAI held it for \leadOpenAI{} percent of the period, Anthropic for \leadAnthropic{} percent, Google for \leadGoogle{} percent and xAI for \leadXAI{} percent.

%% file: tables/tab_ladders.tex
\begin{table}[tbp]\centering\footnotesize
\resizebox{\textwidth}{!}{%
\begin{tabular}{llccccc}
\toprule
\textbf{Ladder} & \textbf{Group} & \textbf{Unit} & \textbf{First month} & \textbf{Advances} & \textbf{Labs} & \textbf{Mean step}\\
\midrule
Intelligence Index (composite) & composite & log pts & 2024-01 & 23 & 4 & 0.037 \\
Coding Index & dimension index & log pts & 2025-02 & 12 & 4 & 0.046 \\
Math Index & dimension index & log pts & 2025-02 & 7 & 3 & 0.015 \\
Agentic Index & dimension index & log pts & 2025-09 & 13 & 6 & 0.031 \\
Composite, open weights & weights & log pts & 2024-01 & 24 & 10 & 0.064 \\
Composite, closed weights & weights & log pts & 2024-01 & 23 & 4 & 0.037 \\
Composite, price $\le$ \$0.25 & price tier & log pts & 2024-01 & 16 & 9 & 0.099 \\
Composite, price $\le$ \$1 & price tier & log pts & 2024-01 & 24 & 10 & 0.066 \\
Composite, price $\le$ \$4 & price tier & log pts & 2024-01 & 27 & 10 & 0.046 \\
Composite, price $\le$ \$16 & price tier & log pts & 2024-01 & 21 & 5 & 0.041 \\
GPQA Diamond & component eval & logit pts & 2024-06 & 13 & 4 & 0.288 \\
MMLU-Pro & component eval & logit pts & 2025-02 & 4 & 2 & 0.122 \\
Humanity's Last Exam & component eval & logit pts & 2025-02 & 13 & 4 & 0.211 \\
LiveCodeBench & component eval & logit pts & 2025-02 & 5 & 2 & 0.331 \\
SciCode & component eval & logit pts & 2025-02 & 9 & 3 & 0.139 \\
AIME 2025 & component eval & logit pts & 2025-08 & 4 & 1 & 0.513 \\
MATH-500 & component eval & logit pts & 2024-12 & 4 & 1 & 0.571 \\
IFBench & component eval & logit pts & 2025-08 & 4 & 3 & 0.174 \\
AA-LCR & component eval & logit pts & 2025-08 & 3 & 2 & 0.123 \\
$\tau^2$-Bench & component eval & logit pts & 2025-09 & 6 & 5 & 0.414 \\
Terminal-Bench Hard & component eval & logit pts & 2025-09 & 9 & 3 & 0.116 \\
CritPt & component eval & logit pts & 2025-11 & 9 & 4 & 0.232 \\
AA-Omniscience accuracy & component eval & logit pts & 2025-11 & 4 & 3 & 0.271 \\
Arena Elo (AA field) & arena & Elo pts & 2024-01 & 3 & 2 & 36.333 \\
\bottomrule
\end{tabular}}
\caption[The quality ladders]{The quality ladders. {\small Each row is a quality ladder (product line) built from the Artificial Analysis (AA) archive. An advance is the arrival of a model whose score exceeds the best score of every model listed earlier, measured on the version of the scale in force on the arrival day. Composite-based ladders and the Coding and Math indices use daily captures (log index); the Agentic Index, component evaluations (logit of accuracy) and the Arena Elo field use the monthly panel. The first point of each ladder is not counted as an advance. Price tiers restrict the composite to models whose blended price (3:1 input:output, USD per million tokens) in their first 30 days on AA is at or below the cap.}}\label{tab:ladders}
\end{table}

%% file: sections/frontier.tex
\section{The Capability Frontier}\label{sec:frontier}

This section establishes the facts about the frontier that the rest of the paper builds on: how large the steps are, how often the leading lab changes, who supplies the advances, and how to measure capability across index versions. All statements concern the frontier of the models AA evaluates, on AA's evaluations.

\input{sections/steps}
\input{sections/destruction}
\input{sections/irt}

%% file: sections/steps.tex
\subsection{Step Sizes}\label{sec:steps}

Are frontier advances in AI incremental, or does progress come in rare large jumps? The answer matters for the welfare and forecasting implications of quality-ladder models. A heavy-tailed step distribution \citep{Kortum1997} makes the timing of a few breakthroughs decisive, whereas a thin-tailed one makes growth predictable from the arrival rate alone.

\begin{figure}[tbp]\centering
\includegraphics[width=0.7\textwidth]{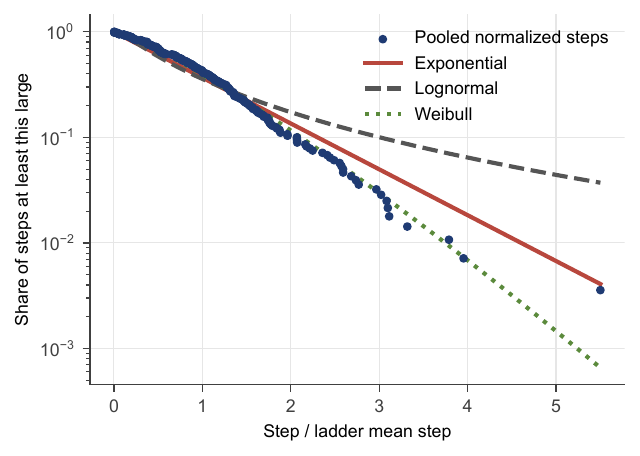}
\caption[Distribution of frontier steps]{Distribution of frontier steps. {\small Empirical complementary CDF of the \nAdv{} frontier steps pooled across ladders, each divided by its ladder's mean step, with maximum-likelihood exponential, lognormal and Weibull fits. Log vertical scale.}}\label{fig:ccdf}
\end{figure}

Because units differ across ladders (log index points, logits, Elo), we study the shape of the distribution on steps normalized by their ladder mean, and compare tail shares within each ladder to a parametric null. Table~\ref{tab:steps} and Figure~\ref{fig:ccdf} summarize the results, which can be stated as three regularities.

\input{\tabpath/tab_steps}

First, the coefficient of variation of steps within a ladder is close to or below one, the value for an exponential distribution. Second, the largest steps do not dominate. On the average ladder the largest fifth of steps contributes \topShareMean{} percent of cumulative progress, slightly less than the \topShareNull{} percent an exponential with the same mean would produce. Only \linesTopSig{} of the \nLinesSteps{} ladders with at least three advances show a top-20 percent share above the exponential null at the 10 percent level. On the composite, the single largest step contributes \compTopOne{} percent of progress (exponential null \compTopOneNull{} percent). Third, on the pooled normalized steps the Weibull fits best, with shape \weibShape{} (above one, so thinner-tailed than the exponential), and a Vuong test \citep{Vuong1989} strongly prefers the exponential to the lognormal ($z=\vuong$). A Hill estimate \citep{Hill1975} on the top quarter of steps gives a tail index of \hill{} (s.e.\ \hillSe{}), far from the region below 2 where a few observations dominate the mean \citep{Clauset2009}. Steps re-expressed on the latest version's scale give the same picture (Vuong $z=\vuongChain$, Weibull shape \weibShapeChain{}).

In economic units, the average composite advance raises the frontier by \compMeanStep{} log points (\compMeanStepPct{} percent), and the median advance is worth \mpMedian{} months of trend progress at the within-version growth rate of \gSteps{} log points a year. The largest advance on the composite, an own improvement by OpenAI in September 2024 (Appendix Table~\ref{tab:events}), is worth \mpMax{} months. \secondedit{The steps of rivals that steal the lead and of leaders that improve on themselves are of the same size: normalized steps average \stepExt{} and \stepInt{}, respectively (Mann--Whitney $p=\mwP$). Rival advancement at the AI frontier thus proceeds through a steady stream of small improvements, roughly matching the leaders' own steps, rather than through occasional large leapfrogs.}{Rival advances and incumbent improvements average \stepExt{} and \stepInt{} times their ladder's mean step, respectively. The Mann--Whitney test finds little evidence of a difference between the two observed step distributions ($p=\mwP$).}

\paragraph{Power, multiplicity and measurement.} Three qualifications bound these results.
\begin{itemize}
\item \emph{Power.} A failure to reject is informative only if the tests could have rejected. In simulations at the sample sizes here (Appendix Table~\ref{tab:power}), the Vuong test detects Pareto tails with indices of 1.5--3 in \powParSmall{} percent of draws even with 22 steps, while it rejects a true exponential in \powSize{} percent of draws. A lognormal with $\sigma=1$ is detected in \powLnLarge{} percent of draws in the pooled sample but only \powLnSmall{} percent with 22 steps. The data therefore rule out power-law steps, but on a single ladder they cannot rule out a moderately skewed lognormal.
\item \emph{Independence.} One release can advance several ladders in the same week, so the \nAdv{} pooled steps are not independent innovations. Collapsing them to \evN{} release events (a family's mean normalized step across the ladders it advanced that week, \evLadders{} ladders on average) leaves the Weibull shape at \evWeib{}, with an interval of \evWeibLo{} to \evWeibHi{} from resampling release events, and a Vuong statistic of \evVuong{}. The evidence against heavy tails is weaker on events than on pooled advances, but it points the same way.
\item \emph{Multiplicity.} After a Benjamini--Hochberg correction \citep{BH1995} across ladders, no ladder has a top-20 percent share significantly above the exponential null.
\item \emph{Measurement.} Section~\ref{sec:irt} shows that the composite index is compressed at the top, which could mechanically shrink large steps. The step distribution on the chaining-free capability scale, which does not share that compression, is also no heavier than exponential (Weibull shape \irtWeib{}, Vuong $z=\irtVuong$), and the evaluation bootstrap of Appendix Table~\ref{tab:irtchecks} keeps the Weibull shape at or above \irtBootWeibLo{}.
\end{itemize}
Accordingly, we read these results as showing no evidence of heavy tails, while recognizing that moderate skewness on individual ladders cannot be ruled out.

The step is the gap between the arriving model and the previous frontier \emph{on the day the model is listed}. Near-simultaneous releases by different labs can split what would otherwise be one larger step, which shortens measured steps. Appendix~\ref{app:more} shows that dropping very small steps does not change the conclusions.

%% file: tables/tab_steps.tex
\begin{table}[tbp]\centering\small
\begin{tabular}{lcccccccc}
\toprule
\textbf{Group} & \textbf{Ladders} & \textbf{Advances} & \textbf{CV} & \textbf{Top-1} & \textbf{Null} & \textbf{Top-20\%} & \textbf{Null} & \textbf{$p<0.10$}\\
\midrule
composite & 1 & 23 & 0.74 & 11 & 16 & 45 & 53 & 0 \\
dimension index & 3 & 32 & 0.93 & 29 & 29 & 60 & 57 & 1 \\
weights & 2 & 47 & 0.93 & 17 & 16 & 49 & 53 & 0 \\
price tier & 4 & 88 & 0.82 & 15 & 17 & 50 & 55 & 0 \\
component eval & 13 & 87 & 0.75 & 39 & 42 & 48 & 53 & 2 \\
arena & 1 & 3 & 0.37 & 48 & 62 & 48 & 62 & 0 \\
\midrule
All ladders & 24 & 280 & 0.79 & 31 & 34 & 50 & 54 & 3 \\
\midrule
\multicolumn{9}{l}{\emph{Pooled steps, normalized by ladder mean ($n=280$)}}\\
\multicolumn{9}{l}{Log-likelihood: exponential $-$280.0, Weibull $-$272.6 (shape 1.21), lognormal $-$325.7 ($\sigma=1.20$)}\\
\multicolumn{9}{l}{Vuong test lognormal vs.\ exponential: $z=-4.05$; Hill tail index (top 70): $\hat\alpha=2.65$ (s.e.\ 0.32)}\\
\bottomrule
\end{tabular}
\caption[Step-size distribution: are frontier advances fat-tailed?]{Step-size distribution: are frontier advances fat-tailed? {\small CV: coefficient of variation of steps within a ladder (1 for an exponential). Top-1 and Top-20\%: share of the ladder's cumulative progress contributed by its largest step and by its largest 20\% of steps, averaged over ladders, in percent. Null: the same share expected if steps were exponential with the ladder's mean (5,000 simulations per ladder). Last column: number of ladders whose top-20\% share exceeds the exponential null at the 10\% level. A negative Vuong statistic favors the exponential. Weibull shape above 1 indicates a thinner tail than the exponential.}}\label{tab:steps}
\end{table}

%% file: sections/destruction.tex
\subsection{Leadership Turnover and Rival Advances}\label{sec:destruction}

\subsubsection{Leader Tenure}

In a quality-ladder model the creative-destruction rate is the hazard with which the producer of the frontier good is replaced. Its counterpart here is the hazard with which the leading lab on a capability ladder is replaced. A spell is a maximal period during which one lab holds a ladder's frontier, and a displacement ends a spell when another lab's model arrives and moves the frontier. An index re-base can also re-order existing models without any arrival; on the composite, \nRebaseSwitches{} of \cdSwitches{} leadership changes are of this kind. They are measurement events rather than innovation and are treated as censoring, as are spells still running at the end of the sample. Table~\ref{tab:tenure} reports exponential and Weibull estimates, and Appendix Figure~\ref{fig:spells} shows the spells.

\input{\tabpath/tab_tenure}

The composite leader is displaced \cdRate{} times a year (95 percent confidence interval \cdRateLo--\cdRateHi), a mean tenure of \cdTenure{} days. The \cdDisp{} displacements exceed the 13 rival advances in Appendix Table~\ref{tab:events} by one, because on 15 May 2024 an index adjustment and the arrival of GPT-4o fall on the same day: on the adjusted index OpenAI already led, so Appendix Table~\ref{tab:events} records GPT-4o as an own improvement, while the spell count attributes the change of leader to the arrival. Counting re-base switches would raise the rate to \cdRateAll{}. Frontier advances on the composite occur \compModelRate{} times a year, more often than displacements, because about half of them are a leader improving on itself. Across all ladders the displacement rate is \allRate{} a year (CI \allRateLo--\allRateHi).

On the composite the hazard is flat in tenure: the Weibull shape is \cdWeib{} (CI \cdWeibLo--\cdWeibHi), consistent with the memoryless value of one. Across all ladders it is \allWeib{} (CI \allWeibLo--\allWeibHi), so the hazard falls somewhat with tenure; the decline comes from the dimension indices and the component evaluations, most of which are observed monthly (the component evaluations and the Agentic Index), so that sampling merges short spells, while the daily price-tier and weights ladders are close to one (Table~\ref{tab:tenure}). Leaders do not become much harder to dislodge the longer they lead, as they would if leadership conferred strong cumulative advantages such as data or users, and the Poisson assumption of \citet{AghionHowitt1992} and \citet{KletteKortum2004} is a fair description of the daily ladders. The measured rate has risen: in a Poisson regression with ladder fixed effects, the 2026 rate is \irrSix{} times the 2024 rate (CI \irrSixLo--\irrSixHi). The rise is not robust, because re-bases were far more frequent in 2026. Dropping spells that start or end within eight weeks after a version break gives a ratio of \irrNoBrk{} (CI \irrNoBrkLo--\irrNoBrkHi), controlling for the number of new models gives \irrArr{} (CI \irrArrLo--\irrArrHi), and on the chaining-free scale of Section~\ref{sec:irt}, which no re-base affects, rival advances were as frequent in 2025 (\thRivTwoFive{} a year) as in 2026 (\thRivTwoSix{}). Holding the version structure fixed is therefore essential: without it, re-bases would masquerade as faster turnover. Leadership changes frequently: about five times a year on the composite, with about six rival advances a year in both 2025 and 2026 on the common component-score scale. The evidence of an increase is sensitive to how index re-bases are handled (Appendix~\ref{app:more}).

\subsubsection{Own Improvement versus Rival Advances}

Table~\ref{tab:decomp} decomposes cumulative frontier progress into the three types of advance, with ladders weighted equally, as product lines in an economy with a continuum of them.

\input{\tabpath/tab_decomp}

Across all \nLines{} ladders, \shIntAll{} percent of progress comes from leaders improving their own frontier model (95 percent confidence interval \shIntAllLo--\shIntAllHi), \shExtAll{} percent from established rivals (CI \shExtAllLo--\shExtAllHi) and \shEntAll{} percent from entrants (CI \shEntAllLo--\shEntAllHi), so rival advances supply \shStealAll{} percent. Entrants matter mainly on the open-weights ladder (\shEntOpen{} percent of its progress) and in the low price tiers. The same release can advance several ladders, yet the pooled rival share remains above one half across alternative aggregations: \aggNN{} percent after dropping the closed-weights duplicate and the four nested price tiers, \aggRE{} percent using a random-effects mean, and \aggAdv{} percent when ladders are weighted by their number of advances.

Resampling by lab produces a 95 percent interval of \clStealAllLabLo--\clStealAllLabHi{} percent for the baseline share, and resampling by quarter gives \clStealAllQLo--\clStealAllQHi{} percent, with both lower bounds near one half (Appendix Tables~\ref{tab:cluster} and~\ref{tab:aggregation}). On the composite alone, own improvements contribute \shIntComp{} percent (CI \shIntCompLo--\shIntCompHi); using official release dates raises the composite's rival share to \stealRel{} percent because the ordering of closely spaced releases affects which lab receives credit.

\subsubsection{Where Rival Advances Come From}

The pooled share mixes two kinds of ladder. On the top frontier (the composite, closed weights, the dimension indices, the component evaluations and the Arena field), the contenders are a handful of large labs. On the stratified sub-frontiers (open weights and the price tiers), many more labs compete. Table~\ref{tab:tiers} splits the share accordingly.

\input{\tabpath/tab_tiers}

Rival advances supply \tierStrat{} percent of progress on the stratified sub-frontiers (lab-cluster CI \tierStratLo--\tierStratHi) and \tierTop{} percent on the top frontier (CI \tierTopLo--\tierTopHi), which cannot be distinguished from one half. Within the top frontier, rivals supply \tierDim{} percent of progress on the Coding, Math and Agentic indices, where different labs lead different capabilities, and \tierComp{} percent on the composite. The stratified ladders share models, versions and labs with the composite, so they are not independent evidence. An exact permutation test over all ways of labelling five of the 24 ladders as stratified gives $p = \tierPerm$, but a wild cluster bootstrap with arriving labs as clusters gives $p = \tierWcb$: the gap is systematic across ladders, and imprecise once the dependence through labs is allowed for.

Crowding near the top does not explain the gap, since the number of rival labs within one median step of the frontier before an advance is small on both kinds of ladder (\rivTop{} and \rivStrat{} on average), and within ladders it does not predict whether the next advance is a rival's (\contB{} points per lab, s.e.\ \contSe{}), as the model of Section~\ref{sec:model} predicts when demand is smooth. What differs between the two kinds of ladder is who competes: the four labs that have held the composite frontier make \tlTopAdv{} percent of the advances on the top frontier but \tlStratAdv{} percent on the stratified ladders, and a given top lab has a model within 0.10 log points of the open-weights frontier in \partOpen{} percent of weeks, against \partComp{} percent on the composite (Appendix Table~\ref{tab:pricebins}). The same pattern holds on the frontier of low-cost variants, where rivals supply \budCwCapRival{} percent of advances (Appendix Table~\ref{tab:budget}).

The contrast with the firm-level evidence is suggestive rather than exact. \citet{GHK2019} find that most U.S.\ growth comes from incumbents improving their own products, and \citet{AkcigitKerr2018} that external innovation is concentrated among small firms. A common explanation is that incumbents own the customer relationship, so a rival's improvement does not transfer the product line. A benchmark frontier has no such friction, because the best score belongs to whoever posts it. The estimates should therefore be read as measures of technological leapfrogging; whether leapfrogging also reallocates sales is the question of Section~\ref{sec:demand}.

%% file: tables/tab_tenure.tex
\begin{table}[tbp]\centering\scriptsize
\resizebox{\textwidth}{!}{%
\begin{tabular}{lcccccc}
\toprule
\textbf{Sample} & \textbf{Spells} & \textbf{Displacements} & \textbf{Years} & \textbf{Rate per year [95\% CI]} & \textbf{Mean tenure (days)} & \textbf{Weibull shape [95\% CI]}\\
\midrule
composite & 21 & 14 & 2.8 & 4.95 [2.70, 8.30] & 74 & 1.13 [0.77, 1.65] \\
composite, re-base switches counted & 21 & 20 & 2.8 & 7.06 [4.32, 10.91] & 52 & 1.07 [0.78, 1.48] \\
dimension index & 35 & 28 & 4.5 & 6.16 [4.09, 8.90] & 59 & 0.74 [0.56, 0.98] \\
weights & 47 & 37 & 5.7 & 6.53 [4.60, 9.01] & 56 & 1.05 [0.81, 1.36] \\
price tier & 86 & 72 & 11.3 & 6.36 [4.97, 8.01] & 57 & 1.15 [0.96, 1.38] \\
component eval & 66 & 51 & 20.3 & 2.52 [1.87, 3.31] & 145 & 0.73 [0.59, 0.91] \\
\midrule
all sub-frontiers & 236 & 189 & 43.6 & 4.34 [3.74, 5.00] & 84 & 0.81 [0.73, 0.91] \\
all lines & 257 & 203 & 46.4 & 4.37 [3.79, 5.02] & 84 & 0.83 [0.75, 0.92] \\
all lines, re-base switches counted & 257 & 233 & 46.4 & 5.02 [4.39, 5.71] & 73 & 0.84 [0.77, 0.93] \\
\midrule
daily lines, spells starting 2024 & 41 & 31 & 7.9 & 3.94 [2.68, 5.59] & 93 & 1.22 [0.92, 1.62] \\
daily lines, spells starting 2025 & 61 & 51 & 9.1 & 5.59 [4.16, 7.35] & 65 & 1.06 [0.87, 1.30] \\
daily lines, spells starting 2026 & 71 & 57 & 6.3 & 9.06 [6.86, 11.74] & 40 & 1.05 [0.85, 1.29] \\
\bottomrule
\end{tabular}}
\caption[Leader tenure and the creative-destruction rate]{Leader tenure and the creative-destruction rate. {\small A spell is a maximal period during which one lab holds the frontier of a ladder. A displacement ends a spell when a model of another lab arrives and moves the frontier. Spells that end because an index re-base re-orders existing models, and spells still running at the end of the sample, are treated as censored, except in rows marked ``re-base switches counted''. Rate: displacements per year at risk (exponential MLE; exact Poisson CI). Mean tenure is its inverse. Weibull shape: below 1 means the hazard of losing the lead falls with tenure, above 1 that it rises; 1 is the memoryless Klette-Kortum/Aghion-Howitt benchmark.}}\label{tab:tenure}
\end{table}

%% file: tables/tab_decomp.tex
\begin{table}[tbp]\centering\scriptsize
\begin{tabular}{lccccccc}
\toprule
\textbf{Sample} & \textbf{Ladders} & \textbf{Advances} & \textbf{Internal} & \textbf{External} & \textbf{Entrant} & \textbf{Counts (I/E/N)}\\
\midrule
composite & 1 & 23 & 48 [22, 73] & 52 [27, 78] & 0 [0, 0] & 43 / 57 / 0 \\
daily sub-frontiers & 8 & 154 & 21 [12, 30] & 67 [57, 78] & 12 [7, 18] & 20 / 67 / 13 \\
monthly sub-frontiers & 15 & 103 & 47 [36, 55] & 48 [39, 58] & 5 [1, 11] & 46 / 48 / 6 \\
all lines & 24 & 280 & 38 [30, 45] & 54 [48, 62] & 8 [4, 12] & 37 / 55 / 8 \\
\midrule
Epoch ECI (external) & 1 & 23 & 33 & 67 & 0 & --- \\
LMArena text (external) & 1 & 10 & 58 & 42 & 0 & --- \\
LMArena WebDev (external) & 1 & 13 & 49 & 51 & 0 & --- \\
\bottomrule
\end{tabular}
\caption[Own improvement versus rival advances (Akcigit--Kerr shares)]{Own improvement versus rival advances (Akcigit--Kerr shares). {\small Shares of cumulative frontier progress (sum of steps) contributed by internal advances (the frontier lab improves on its own frontier model), external advances (an established rival takes the frontier) and entrant advances (a lab less than 365 days old takes the frontier), in percent. Pooled rows weight every ladder equally. Brackets: 95\% bootstrap intervals resampling advances within ladders (2,000 draws for the composite, 500 otherwise). Counts: shares of the number of advances. External ladders are described in Section~\ref{sec:robust}; for them only the step shares are computed, without bootstrap intervals, and the counts are marked ---.}}\label{tab:decomp}
\end{table}

%% file: tables/tab_tiers.tex
\begin{table}[tbp]\centering\footnotesize
\resizebox{\textwidth}{!}{%
\begin{tabular}{lcccccc}
\toprule
 & \textbf{Ladders} & \textbf{Adv.} & \textbf{Labs} & \textbf{Rival (\%)} & \textbf{Adv.-weighted} & \textbf{Lab-cluster 95\% CI}\\
\midrule
All ladders & 24 & 280 & 19 & 62 & 71 & [50, 95] \\
Top frontier & 19 & 168 & 11 & 55 & 61 & [43, 95] \\
\quad Composite and closed weights & 2 & 46 & 4 & 52 & 52 & [32, 100] \\
\quad Coding, Math and Agentic indices & 3 & 32 & 6 & 81 & 86 & [65, 100] \\
\quad Component evaluations & 13 & 87 & 10 & 52 & 58 & [41, 92] \\
\quad Arena Elo & 1 & 3 & 2 & 26 & 26 & --- \\
Stratified sub-frontiers & 5 & 112 & 17 & 86 & 87 & [79, 97] \\
\quad Open weights & 1 & 24 & 10 & 91 & 91 & [72, 100] \\
\quad Price tiers & 4 & 88 & 16 & 85 & 86 & [76, 97] \\
\midrule
\multicolumn{7}{l}{\emph{Rival advance (=1), linear probability, percentage points}} \\
Rivals within one median step, ladder FE & \multicolumn{6}{r}{$-$0.6 (1.8)} \\
Rivals within two median steps, ladder FE & \multicolumn{6}{r}{0.3 (1.2)} \\
Labs listed on the ladder (tens), ladder FE & \multicolumn{6}{r}{$-$0.5 (2.5)} \\
Across ladders: share on labs listed (tens) & \multicolumn{6}{r}{2.5 (7.2)} \\
Top frontier (vs stratified) & \multicolumn{6}{r}{$-$20.8 (4.9)} \\
\quad + rivals within one step & \multicolumn{6}{r}{$-$20.8 (4.9)} \\
\quad + labs listed (tens) & \multicolumn{6}{r}{$-$22.1 (5.0)} \\
\bottomrule
\end{tabular}}
\caption[Where rival advances come from: ladder tiers and the number of competitors]{Where rival advances come from: ladder tiers and the number of competitors. {\small Upper panel: share of frontier progress from external and entrant advances, ladders weighted equally (and by their number of advances); Labs: labs that made an advance. The top frontier comprises the composite, the closed-weights ladder, the three dimension indices, the thirteen component evaluations and the Arena field; the stratified sub-frontiers are the open-weights ladder and the four price tiers. Intervals resample the arriving labs with replacement (500 draws). Lower panel: advance-level regressions of an indicator for a rival advance; rivals within $k$ median steps counts labs other than the incumbent leader whose best model was within $k$ times the ladder's median step of the frontier just before the advance; labs listed counts labs with any model on the ladder. Standard errors clustered by ladder in parentheses (heteroskedasticity-robust in the cross-ladder row, which weights ladders by advances). The tier rows report the top-minus-stratified difference. ---: the Arena ladder has advances by only two labs, too few to resample.}}\label{tab:tiers}
\end{table}

%% file: sections/irt.tex
\subsection{A Chaining-Free Capability Scale}\label{sec:irt}

The composite index changes version, and log index points on different versions are not the same unit. Three ways of measuring frontier growth on the composite give very different answers: \gSteps{} log points a year from within-version steps, \gChain{} when each step is re-expressed on the latest version through the chained version maps, and \gChainTrend{} from the trend of the chained frontier level. A capability scale that needs no chaining explains the gap and provides a check on the main statistics.

\paragraph{Model.} AA's component evaluations (GPQA, Humanity's Last Exam, LiveCodeBench, the Terminal-Bench and $\tau$-bench suites, AA-Omniscience and others) are fixed tests, so they are not re-based when the composite is. For model family $m$ and evaluation $b$, let $y_{mb}$ be the logit of the family's accuracy (best variant, median over months). We estimate
\begin{equation}
y_{mb} = c_b + a_b\, \theta_m + e_{mb}
\end{equation}
by alternating least squares on the incomplete family-by-evaluation matrix, normalizing $\theta$ to mean zero and unit standard deviation, with a small ridge penalty for families observed on few evaluations. This is the continuous-response analogue of a two-parameter IRT model, the approach behind the Epoch Capabilities Index. The scale covers \irtFamilies{} families and \irtEvals{} evaluations. Within versions, $\theta$ and the log index have a median correlation of \irtCorr{}. Because the two measures share component scores, if a model scores better from having seen test questions or learned benchmark-specific strategies, the same advantage can raise its fitted $\theta$. Putting scores on a common scale addresses changes in the composite's scoring rule, whereas separate evaluations on unfamiliar tasks are needed to test transfer beyond the benchmarks.

\paragraph{Decomposing the growth rates.} Table~\ref{tab:irt} decomposes the three growth rates. On $\theta$, the frontier advances \gTheta{} standard deviations a year (evaluation-bootstrap range \irtBootGLo--\irtBootGHi). How many log index points that is depends on the exchange rate between $\theta$ and the index: one standard deviation of $\theta$ is worth (i) \kAll{} log points across all models in a version, (ii) \kTop{} among the top quartile of $\theta$, and (iii) \kFrontier{} along the composite's own advances. The composite is compressed at the top, so a log step at the frontier stands for much more capability than the same log difference lower down. The compression is robust: $\theta$ estimated only from each family's first three months of scores gives \irtEarlySd{} standard deviations per log point along the frontier, and the evaluation bootstrap gives \irtBootSdLo{} to \irtBootSdHi{}, against \sdPerLogAll{} in the cross-section.

Because the frontier exchange rate is computed from the same composite advances whose growth it converts, this exercise decomposes the gap between the growth measures rather than validating them externally, and the closeness of \gImpliedFrontier{} to the within-version \gSteps{} log points a year is largely by construction. What the decomposition shows is \emph{why} the chained measures are larger. The version maps are estimated on all models shared by two versions, mostly models well below the frontier, and applying that average exchange rate to frontier models inflates their measured progress. Within-version steps are the right unit for the composite, and $\theta$ is the right unit for comparing progress over the whole period. A composite step and the corresponding change in $\theta$ are only moderately correlated (\corrStepTheta{} over \nPairs{} advances), so individual steps are measured with considerable noise.

\input{\tabpath/tab_irt}

\paragraph{Measurement checks.} The scale assumes that one dimension of capability, with stable evaluation parameters, underlies the \irtEvals{} evaluations, and three checks bear on this assumption. The first eigenvalue of the evaluations' correlation matrix is \dimRatio{} times the second and accounts for \dimShare{} percent of the total, so one factor dominates, although coding, agentic and knowledge evaluations do not load equally. Estimated separately on families first listed before and after July 2025, the relative discriminations of the \driftEvals{} evaluations observed in both cohorts correlate at \driftCorr{}, with a median change of \driftMed{}; the hardest recent evaluations (CritPt, Humanity's Last Exam) discriminate more among the later, stronger models. And the scale covers \covAdv{} percent of the models that advanced the composite and \covFam{} percent of composite families, with uncovered families further from the frontier, so coverage does not bias the frontier. The scale is therefore a good summary of frontier capability but not a measurement-invariant one; its uncertainty is reported through the evaluation bootstrap.

\paragraph{The $\theta$ ladder.} The frontier of $\theta$ (Appendix Table~\ref{tab:robust} and Figure~\ref{fig:irt}) has \irtAdv{} advances. Its steps are no heavier-tailed than exponential (Weibull shape \irtWeib{}, Vuong $z=\irtVuong$), and the leader is displaced \irtRate{} times a year. Rival advances account for \irtSteal{} percent of progress, but this split is fragile (Appendix Table~\ref{tab:irtchecks}). Re-estimating $\theta$ from each family's first three months of scores, which correlates \irtEarlyCorr{} with the baseline $\theta$, moves it to \irtEarlySteal{} percent. Resampling evaluations gives a range of \irtBootStealLo--\irtBootStealHi{} percent. Near the top, small changes in $\theta$ reorder near-tied models and so re-attribute advances between the leader and its rivals. The $\theta$ ladder confirms the step and displacement results, but it cannot pin down the own-versus-rival split on a single frontier. That is the reason the paper relies on pooled evidence across ladders for that split.

%% file: tables/tab_irt.tex
\begin{table}[tbp]\centering\small
\begin{tabular}{lc}
\toprule
 & \textbf{Value}\\
\midrule
Frontier growth on $\theta$ (SD per year) & 0.98 \\
Log index per SD of $\theta$, all models (time-weighted over versions) & 0.78 \\
Log index per SD of $\theta$, top quartile of $\theta$ & 0.42 \\
Log index per SD of $\theta$, along composite advances & 0.29 \\
\midrule
Implied composite growth at the all-model rate (log pts per year) & 0.77 \\
Implied composite growth at the top-quartile rate & 0.41 \\
Implied composite growth at the frontier rate & 0.28 \\
\midrule
Measured: sum of within-version steps & 0.30 \\
Measured: steps re-expressed on the final version & 0.85 \\
Measured: trend of the chained frontier level & 2.05 \\
\bottomrule
\end{tabular}
\caption[Reconciling growth rates with a chaining-free capability scale]{Reconciling growth rates with a chaining-free capability scale. {\small $\theta$: factor-analytic IRT capability of 520 model families estimated from 30 AA component evaluations (logit accuracy, best variant, median over months); median within-version correlation with the composite log index 0.96. Exchange rates: slope of the composite log index on $\theta$ within each index version, averaged with weights equal to version duration; the frontier rate is the ratio of summed log steps to summed $\theta$ changes over the 20 composite advances where both models have $\theta$.}}\label{tab:irt}
\end{table}

%% file: sections/demand.tex
\section{Is the Capability Lead Worth Demand?}\label{sec:demand}

A rival advance on a leaderboard transfers the top score; whether it also transfers demand is the question of this section. Three different objects are involved, and we keep them apart. The first is the \emph{association} between a lab's capability position and its demand. The second is the \emph{effect of first place}: whether being at the top of a public leaderboard, holding capability fixed, raises demand. The third, studied in Section~\ref{sec:escape}, is how rivals' \emph{public release behavior} responds to losing the lead.

The main demand measure is OpenRouter \citep{OpenRouter2026}, an API marketplace that publishes weekly token usage for every model it serves, aggregated here to labs by each model's slug prefix. Until \orCut{} the rankings list every model with usage; afterwards only the top models are listed. OpenRouter is skewed toward developers, smaller firms and open-weight models, and most traffic to the large closed labs goes through their own APIs. As a second, coarser market outcome we use the Ramp AI Index \citep{Ramp2026}, the monthly share of U.S.\ businesses on Ramp's card and bill-pay platform that pay each AI vendor; it covers OpenAI, Anthropic, xAI, DeepSeek and Mistral but not Google.

\subsection{Capability Position and Demand}

Within a lab over time, being closer to the frontier goes with a larger OpenRouter share (Table~\ref{tab:openrouter}): 0.10 log points closer is associated with about \orDTen{} percent more tokens (coefficient \orD{}, s.e.\ \orDSe{}), and \orDCtrl{} (s.e.\ \orDCtrlSe{}) when the lab's recent listings are controlled for. The relationship should be read as an association, since a new release both moves a lab toward the frontier and attracts trial use, and prices, distribution and promotions also vary within labs over time. We do not use model-level specifications with product and week fixed effects, since newly launched models typically peak in relative capability while their usage is still ramping up, which biases the within-model slope.

The Coding Index shows a different pattern (lower rows of the upper panel of Table~\ref{tab:openrouter}). Position on it is unrelated to a lab's share (\orCodD{}, s.e.\ \orCodDSe{}), and the leader coefficient is positive but imprecise (\orCodLead{}, s.e.\ \orCodLeadSe{}). One reading is that automated coding scores track what developers value less closely than the composite does: the AA Coding Index and the LMArena WebDev leaderboard, which ranks models by human preference in web development, name the same leading lab on only \agrWeb{} percent of days, about as often as chance (Section~\ref{sec:robust}). Where the benchmark signal is noisier, demand has less reason to follow it.

\input{\tabpath/tab_openrouter}

\subsection{The Effect of First Place}

Figure~\ref{fig:firstplace} collects every design that bears on first place (details in Appendix Table~\ref{tab:firstplace}). Two use changes in the leaderboard that leave the models unchanged.

\paragraph{Re-bases.} When AA re-bases its index, it re-scores existing models with a new battery of evaluations. The labs do nothing, but positions move, and in \rbRebases{} level-shifting index breaks (re-bases and minor adjustments, Appendix Table~\ref{tab:versions}) with OpenRouter coverage a lab lost first place \rbLoseN{} times and another gained it \rbGainN{} times (one re-base broke a tie for first), typically on a relative score change of \rbSwitchMaxDd{} log points. A re-base changes the score, the rank and the information users receive at once, so the design identifies the total effect of a public re-scoring on demand rather than the effect of the first-place label by itself. Gaining first place in this way changes the new leader's log share by \rbGain{} (s.e.\ \rbGainSe{}; Appendix Table~\ref{tab:rebase}). The new leader's share rose relative to the other contenders in only \rbEvPos{} of the \rbEvN{} switches, and dropping one re-base at a time keeps the estimate between \rbLooLo{} and \rbLooHi{}. But the design is noisy: moving each re-base by 8 or 12 weeks while keeping its shocks gives placebo estimates from \rbPlLo{} to \rbPlHi{}, as large in magnitude as the effects the interval cannot exclude.

\paragraph{LMArena re-estimation.} LMArena re-estimates its ratings from new votes every few days. Holding fixed the models listed in two consecutive weeks, a lab's best rank changes only because ratings are re-estimated. Over \arWeeks{} week pairs and \ArRankN{} such rank changes among labs in the top ten, a lab's OpenRouter share does not rise when its Arena rank improves: the effect of moving one rank higher is \ArRank{} log points (s.e.\ \ArRankSe{}, permutation $p=\ArRankP{}$), the opposite of the sign a rank premium would produce, and \ArRankNe{} (s.e.\ \ArRankNeSe{}) for labs with no new Arena entry that week. First place on Arena changed only \ArGainN{} times this way, too few to estimate its effect separately.

\paragraph{Associations.} Conditional on position, holding first place on AA adds nothing in the panel (\orLead{}, s.e.\ \orLeadSe{}), and in the \orGainN{} weeks in which a lab takes the lead with a new model its share does not rise relative to the week before (\orGain{}, s.e.\ \orGainSe{}). That week is not a clean reference, because a new model often reaches OpenRouter a few days before AA lists it (Section~\ref{sec:data}): the lab's share is already higher in week $-1$ than in weeks $-3$ and $-2$ (\orGainWOne{}, s.e.\ \orGainWOneSe{}). Measured against weeks $-3$ and $-2$, the change in weeks 0--8 is \orGainR{} (s.e.\ \orGainRSe{}). It is not significant, and it includes the launch effect of the new model that took the lead, so it bounds the premium from above rather than measuring it. Enterprise adoption on Ramp does not rise in the month after a vendor holds first place (\rampLead{}, s.e.\ \rampLeadSe{}).

\begin{figure}[tbp]\centering
\includegraphics[width=0.92\textwidth]{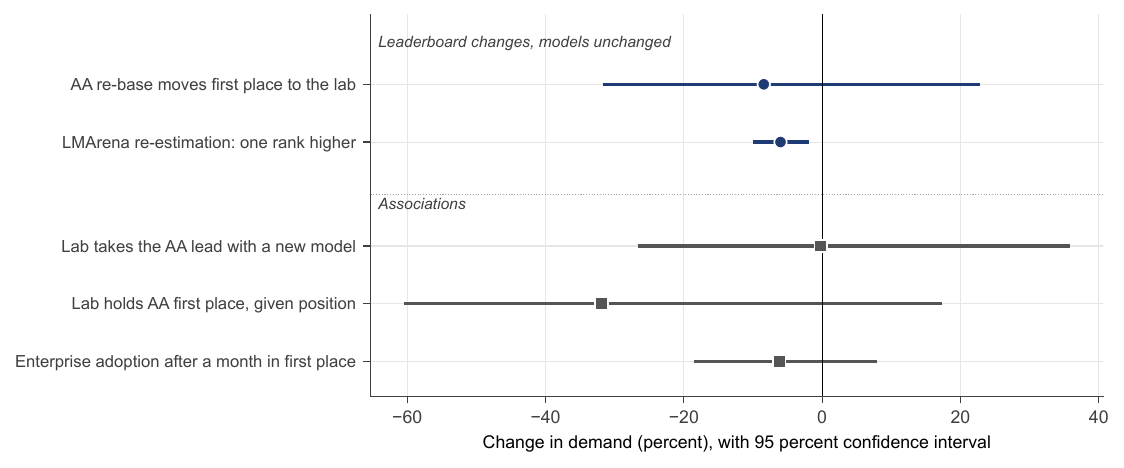}
\caption[The demand premium for first place across designs]{The demand premium for first place across designs. {\small Percent change in demand, with 95 percent confidence intervals. Rows 1--4: a lab's share of OpenRouter tokens; row 5: the share of U.S.\ businesses on Ramp paying the vendor. Circles: leaderboard changes that leave the models unchanged (AA re-bases that move first place; LMArena rating re-estimations among an unchanged set of models). Squares: associations in the OpenRouter panel and event study and in Ramp data. Details in Appendix Table~\ref{tab:firstplace}.}}\label{fig:firstplace}
\end{figure}

\paragraph{What the evidence shows.} No design finds a premium for first place, but none delivers a precise zero either. The re-base design has few switches among two or three labs and placebo noise of the same size as the effects of interest; the Arena design has many rank changes but almost no changes of first place; and the associations are confounded by releases. The most precise designs exclude a large premium, with upper ends of about \orLeadHi{} percent for holding first place in the panel and \rbGainHiPct{} percent for re-base switches. The event study of taking the lead with a new model is less informative, with upper ends of \orGainHi{} percent against week $-1$ and \orGainRHi{} percent against weeks $-3$ and $-2$. A modest premium cannot be ruled out. Demand rises gradually with proximity to the frontier rather than jumping at first place, consistent with the horizontal and vertical differentiation that \citet{DFT2026} document in OpenRouter and Azure usage. Within these limits, a rival advance appears to reallocate OpenRouter demand gradually, if at all, and the top position does not seem to carry a market of its own.

%% file: tables/tab_openrouter.tex
\begin{table}[tbp]\centering\scriptsize
\resizebox{\textwidth}{!}{%
\begin{tabular}{lcccc}
\toprule
\textbf{Sample} & \textbf{Leader} & \textbf{Position $d$} & \textbf{Obs.} & \textbf{Labs}\\
\midrule
Intelligence Index (composite), main (full coverage, all tokens) & \secondse{$-0.384$}{0.277} & \secondse{$4.858$}{1.971} & 1567 & 20 \\
Intelligence Index (composite), new-release controls & \secondse{$-0.367$}{0.240} & \secondse{$3.946$}{2.050} & 1567 & 20 \\
Intelligence Index (composite), paid tokens only & \secondse{$-0.349$}{0.273} & \secondse{$4.519$}{1.701} & 1564 & 20 \\
Intelligence Index (composite), all weeks & \secondse{$-0.483$}{0.340} & \secondse{$3.956$}{1.849} & 1849 & 20 \\
Coding Index, main (full coverage, all tokens) & \secondse{$0.547$}{0.395} & \secondse{$-0.644$}{1.572} & 814 & 17 \\
Coding Index, new-release controls & \secondse{$0.593$}{0.381} & \secondse{$-1.029$}{1.722} & 814 & 17 \\
Coding Index, paid tokens only & \secondse{$0.575$}{0.367} & \secondse{$-1.074$}{1.471} & 811 & 17 \\
Coding Index, all weeks & \secondse{$0.694$}{0.524} & \secondse{$-1.427$}{2.177} & 1104 & 17 \\
\midrule
\multicolumn{5}{l}{\emph{Event study, composite: weeks 0--8 relative to week $-1$, log share}}\\
Lab gains the lead (17 events) & \secondse{$-0.002$}{0.157} & weeks $\le{}-2$: \secondse{$-0.213$}{0.084} & 4730 & 20 \\
Lab loses the lead (17 events) & \secondse{$0.070$}{0.165} & weeks $\le{}-2$: \secondse{$-0.060$}{0.134} & 4704 & 20 \\
\midrule
\multicolumn{5}{l}{\emph{Event study, composite: weeks 0--8 relative to weeks $-3$ to $-2$, log share}}\\
Lab gains the lead (17 events) & \secondse{$0.122$}{0.191} & week $-1$: \secondse{$0.124$}{0.064} & 4730 & 20 \\
Lab loses the lead (17 events) & \secondse{$0.113$}{0.168} & week $-1$: \secondse{$0.043$}{0.078} & 4704 & 20 \\
\bottomrule
\end{tabular}}
\caption[Frontier position and demand: OpenRouter token shares]{Frontier position and demand: OpenRouter token shares. {\small Dependent variable: log of the lab's share of weekly OpenRouter tokens (all models listed in the public rankings, lab = slug prefix). Upper panel: two-way fixed-effects regressions (lab and week) on a leader dummy and the lab's position $d$ on the ladder, censored at $-0.30$; standard errors clustered by lab. Main sample: weeks up to 2026-05-11, after which the archived rankings list only the top models. Event study: stacked windows around weeks in which a lab takes (loses) the ladder's frontier (weeks $-8$ to $+12$), other contender labs as controls, lab-by-event and event-by-week fixed effects, with separate indicators for weeks 9--12 and for the other pre-event weeks (weeks $\le{}-2$ in the first panel; weeks $\le{}-4$ and week $-1$, reported, in the second), so that the reference is exactly the period in the panel heading. The second panel uses weeks $-3$ to $-2$ as reference because a new model often reaches OpenRouter a few days before AA lists it. Standard errors clustered by lab in parentheses.}}\label{tab:openrouter}
\end{table}

%% file: sections/escape.tex
\section{Do Labs Respond to Losing the Lead?}\label{sec:escape}

If a lead were valuable, labs that lose it should try to regain it. This section asks whether they do. The outcomes are what the leaderboard records: when a lab lists a model, whether the model beats its own best, and whether it cuts the list price of an existing model. The design identifies the response of release timing and list prices to an overtake.

\subsection{Design}

A regression of hazards on position confounds two things: position depends on a lab's own past releases, and labs that are often near the frontier are large and release often in any position. We therefore use variation in position that the lab does not choose. When lab $k$ moves the frontier, every other lab's position $d_{jt}$ (its best score minus the best score of all other labs, on the version in force) changes without anything $j$ did. Labs within 0.05 log points of the frontier, or leading, just before the overtake are treated; labs more than 0.15 behind, whose position barely changes, are controls.

The model of Section~\ref{sec:model} says what to expect. A displaced leader moves toward the peak of the incentive function: under winner-take-all demand its incentive jumps from nothing to the maximum, the escape and leapfrogging logic in its starkest form, while under smooth demand it barely changes. A close follower overtaken by a third lab moves away from the peak. The pooled treated group mixes the two cases; the displaced leader is the sharp test.

Following the stacked design of \citet{Cengiz2019}, we stack the \esEvents{} overtakes on the four daily ladders (composite, coding, open and closed weights), with eight weeks before and sixteen after, and estimate
\begin{equation}
y_{j,e,\tau} = \sum_{\tau\neq -1} \beta_\tau\, \mathbf{1}[\text{treated}_{j,e}]\,\mathbf{1}[\tau] + \alpha_{j,e} + \gamma_{e,\tau} + \varepsilon_{j,e,\tau},
\end{equation}
with lab-by-event and event-by-relative-week fixed effects and standard errors clustered by lab. The pooled estimates group weeks into $-4$ to $-1$, 0 to 8 and 9 to 16, measured against weeks $-8$ to $-5$. Outcomes are the weekly indicators that lab $j$ lists any model, lists a model above its own best, or lists a \emph{contest} model within 0.05 of the frontier. There are \esTreated{} treated and \esControl{} control lab-events from \esLabs{} labs, but only \efTreatedLabs{} distinct labs are ever treated, so the effective number of independent units is small. We report wild cluster bootstrap $p$-values \citep{CGM2008} with labs as clusters alongside the clustered standard errors. Because the closed-weights ladder coincides with the composite (Section~\ref{sec:data}), each composite overtake enters the stack twice; the composite-only row of Table~\ref{tab:eventstudy} avoids this duplication and gives estimates of the same sign.

\subsection{Results}

Overtaken labs do not accelerate (Table~\ref{tab:eventstudy}; event-time coefficients in Appendix Figure~\ref{fig:eventstudy}). In weeks 0 to 8 after a rival takes the frontier, the weekly listing probability of neck-and-neck labs changes by \esRelPp{} percentage points relative to far-behind labs (s.e.\ \esRelSePp{}, against a baseline of \esRelBase{} percent a week), and the upper end of the 95 percent interval, \esRelHi{} points, is \esRelHiRel{} percent of the baseline (wild bootstrap $p=\wcbRel{}$ for the decline; \wcbImp{} for beating the own best). The displaced leader shows no acceleration either (\esLeadRel{} points, s.e.\ \esLeadRelSe{}). The estimates are similar for post windows of 0--4 and 0--12 weeks (\winFourRel{} and \winTwelveRel{} points for any listing), and excluding the events that coincide with a wave of releases by other labs (keeping \quietN{} of \efEvents{}) makes them more negative (\quietRel{}).

\input{\tabpath/tab_eventstudy}

\paragraph{Placebo overtakes.} This post-overtake decline is mechanical: labs typically sit near the frontier precisely because they have just released a model (\esFreshShare{} percent of treated lab-events had listed one in the previous four weeks, against \esFreshShareCtrl{} percent of control lab-events), and a lab that has just released tends to release less for a while. If this is the explanation, the same decline should appear when nobody overtakes anybody. Table~\ref{tab:placebo} re-runs the design on all \plWeeks{} ladder-weeks without a frontier advance. The placebo ``effects'' are \plRel{} points for any listing and \plImp{} for beating the own best, against \plRelReal{} and \plImpReal{} after real overtakes, and for these two outcomes the real estimates are typical draws from the distribution of matched placebo samples (shares of draws at or below them \plRelP{} and \plImpP{}). For contest models the real decline is larger than in most draws (\plConP{}), because the frontier they are measured against has just moved up (Appendix~\ref{app:more}). Restricting the placebo to weeks followed by eight weeks without any advance gives similar declines for beating the own best and for contest models; for any listing the estimate is close to zero and imprecise.

\input{\tabpath/tab_placebo}

\paragraph{A fast margin.} The absence of a release response could mean that being overtaken costs little, as the model says, or that development is too slow for any response to show within sixteen weeks. Prices separate the two, because a lab can cut the list price of an existing model within days. Treated labs do not cut the prices of their closed-weights models more often after an overtake (\pcReal{} points, s.e.\ \pcRealSe{}, baseline \pcBase{} percent a week; Appendix Table~\ref{tab:margins}). Price cuts are rare, so the test has little power: its minimum detectable effect at 80 percent power is \pcMde{} points, \pcMdeRel{} percent of the baseline. Although the absence of price cuts weighs modestly against the slow-development explanation, the limited power of the test prevents ruling it out. Rivals also do not time releases to follow a frontier advance (\foRel{} points, s.e.\ \foRelSe{}; Table~\ref{tab:placebo}).

\subsection{Position and Hazards}

Hazards by position complete the picture (Appendix Tables~\ref{tab:escape} and~\ref{tab:holdback}). Within labs, the hazard of beating one's own best rises with the distance to the frontier: a lab that has fallen behind returns with a larger improvement, which is catch-up rather than escape, and a Lind--Mehlum test \citep{LindMehlum2010} supports an inverted U in only \nLMpass{} of \nLMtests{} specifications. Near the top, a neck-and-neck leader and a follower move the frontier about equally often (difference \neckLead{} points, s.e.\ \neckLeadSe{}), as smooth demand implies.

Leaders far ahead, however, coast more than the model predicts. With lab and quarter fixed effects, a lead above 0.05 log points changes the weekly probability of moving the frontier by \coClearPc{} points relative to followers with product-cycle controls (s.e.\ \coClearPcSe{}), and by \coClearNb{} points when weeks close to an index re-base are dropped; the calibrated model implies a decline of the incentive of only \coastRatio{} percent at a lead of 0.10. One explanation is strategic release timing, holding a finished model back until a rival closes in. The data give it little support. Leaders do not become more active after a rival's near miss than after a release that poses no threat (\hbNearAdv{} points, s.e.\ \hbNearAdvSe{}), and overtaken labs that had not released for months, and may have had a model in hand, do not respond either. Only a comparison across ladders within the same lab-week finds that leaders' new models target threatened ladders, and it rests on \hbCrossEp{} OpenAI episodes.

\paragraph{Interpretation.} Release timing and prices are where strategic responses should show up first, so their absence within sixteen weeks is informative. What the data reject is escape competition in which overtaken labs visibly accelerate their releases, which is what winner-take-all demand would produce; a large price response is unlikely, a small one cannot be ruled out.

%% file: tables/tab_eventstudy.tex
\begin{table}[tbp]\centering\small
\begin{tabular}{lccc}
\toprule
 & \textbf{Lists any model} & \textbf{Beats own best} & \textbf{Contest model}\\
\midrule
Four daily ladders & $-3.2$ & $-4.8$ & $-4.8$ \\
 & (2.0) & (1.0) & (0.9) \\
Composite only & $-1.3$ & $-4.4$ & $-5.1$ \\
 & (2.2) & (1.3) & (1.6) \\
Four ladders, product-cycle controls & $-3.5$ & $-5.1$ & $-4.9$ \\
 & (1.9) & (1.0) & (0.9) \\
Displaced leader only (vs far laggards) & $-3.5$ & $-4.1$ & $-5.9$ \\
 & (2.8) & (1.7) & (2.7) \\
\midrule
Four ladders, weeks 9--16 & $-3.0$ & $-3.4$ & $-5.3$ \\
 & (1.7) & (1.0) & (1.0) \\
Four ladders, weeks $-4$ to $-1$ & $0.4$ & $-0.3$ & $-0.4$ \\
 & (2.2) & (2.7) & (1.9) \\
\midrule
Baseline weekly rate, treated (\%) & 20.8 & 12.2 & 11.6 \\
Upper 95\% bound, weeks 0--8 (pp) & $0.8$ & $-2.7$ & $-3.0$ \\
\bottomrule
\end{tabular}
\caption[Response to a rival overtake: stacked event study]{Response to a rival overtake: stacked event study. {\small Events: the 76 weeks in which a lab moved the frontier of the composite, coding, open-weights or closed-weights ladder. Treated: other labs within 0.05 log points of the frontier (or leading) at the start of the event week (129 lab-events); controls: labs more than 0.15 behind (1036 lab-events). Coefficients: change in the weekly probability for treated relative to control labs in weeks 0--8 after the event (rows 1--4), in weeks 9--16, and in weeks $-4$ to $-1$, all relative to weeks $-8$ to $-5$, with lab-by-event and event-by-week fixed effects; standard errors clustered by lab. Product-cycle controls: indicators for a listing by the lab 1, 2--4 and 5--8 weeks earlier. Contest model: a model within 0.05 of the frontier at the start of the week. Coefficients in percentage points, standard errors in parentheses.}}\label{tab:eventstudy}
\end{table}

%% file: tables/tab_placebo.tex
\begin{table}[tbp]\centering\footnotesize
\begin{tabular}{lccc}
\toprule
 & \textbf{Lists any model} & \textbf{Beats own best} & \textbf{Lists a contest model}\\
\midrule
Real overtakes & \secondse{$-$3.2}{2.0} & \secondse{$-$4.8}{1.0} & \secondse{$-$4.8}{0.9} \\
Placebo: all weeks without an advance & \secondse{$-$3.6}{1.5} & \secondse{$-$5.4}{1.5} & \secondse{$-$2.9}{0.9} \\
Placebo: no advance in the following eight weeks & \secondse{$-$0.1}{4.2} & \secondse{$-$8.6}{1.0} & \secondse{$-$6.5}{1.2} \\
Placebo: mean of 200 matched draws & $-$3.2 & $-$5.2 & $-$2.7 \\
Share of draws at or below the real estimate & 0.51 & 0.62 & 0.03 \\
\midrule
\multicolumn{4}{l}{\emph{Lab-week panel: another lab moved the frontier in the previous four weeks}} \\
Effect on the lab's weekly hazard & \secondse{$-$0.7}{1.1} & \secondse{$-$0.6}{0.6} & \secondse{$-$1.4}{0.6} \\
\quad additional effect if neck-and-neck & \secondse{2.7}{3.0} & \secondse{1.5}{2.2} & \secondse{$-$0.5}{2.5} \\
\bottomrule
\end{tabular}
\caption[Real and placebo overtakes, and follow-on releases]{Real and placebo overtakes, and follow-on releases. {\small Upper panel: effect on neck-and-neck labs ($d>-0.05$) relative to labs far behind ($d\le-0.15$) in weeks 0--8, relative to weeks $-8$ to $-5$, in percentage points, from the stacked design of Table~\ref{tab:eventstudy} (lab-by-event and event-by-week fixed effects, standard errors clustered by lab). Placebo events are weeks in which no lab moved the ladder's frontier, with treated and control labs defined from positions at the start of the week in the same way (435 weeks, 805 treated lab-events). Matched draws sample as many placebo weeks per ladder as there are real overtakes. Lower panel: linear probability models on the lab-week panels of the four daily ladders with lab-by-ladder and quarter-by-ladder fixed effects, indicators for a listing 1, 2--4 and 5--8 weeks earlier, and an indicator for another lab's advance 5--8 weeks earlier; standard errors clustered by lab.}}\label{tab:placebo}
\end{table}

%% file: sections/robustness.tex
\section{Robustness and Limits}\label{sec:robust}

The ladders, events and re-bases are repeated observations of a small number of labs, so the number of independent units is much smaller than the number of advances. Table~\ref{tab:keyresults} lists the key results with the information behind each of them and the interval or test that accounts for the dependence. Appendix~\ref{app:more} reports the robustness checks in detail; the following matter most for the conclusions.

\input{\tabpath/tab_keyresults}
\begin{itemize}
\item \emph{Specification curves.} Across \specN{} combinations of unit, scale, ladder set, weights and minimum step, the pooled rival share ranges from \specMin{} percent to \specMax{} percent. Across \specEvN{} specifications of the event study, \specEvNeg{} point estimates are negative and \specEvSigPos{} is significantly positive.
\item \emph{Reasoning budget.} Scoring every family at its lowest-scoring variant leaves the composite's rival share at \budLowRival{} percent and its step shape at a Weibull parameter of \budLowWeib{}.
\item \emph{Units and timing.} Treating every reasoning-effort variant as a separate model lowers the pooled rival share to \shStealAllVar{} percent. Re-timing arrivals by official release dates or first OpenRouter availability moves most families by a few days but raises the composite's share to \stealRel--\stealOrf{} percent.
\item \emph{Other measures of the frontier.} The composite leader is the LMArena text leader on \agrText{} percent of days (\agrTextExp{} percent if unrelated) and the Epoch Capabilities Index leader on \agrEci{} percent (\agrEciExp{} percent), and in \agrEciConf{} percent of AA leadership changes the same lab leads the ECI at some point between a month before and two months after. Coding is the exception: the AA Coding Index and the LMArena WebDev leaderboard name the same lab on only \agrWeb{} percent of days, about as often as chance. Ladders built from these external measures show rival shares of \stealEci{} percent (ECI), \stealArena{} percent (LMArena text) and \stealWebdev{} percent (WebDev), and step shapes at or above one.
\item \emph{A fixed set of evaluations.} The AA composite changes its evaluations over time. Only GPQA and a saturated coding test are reported throughout 2024--2026, so we build a monthly frontier on the five evaluations with the widest coverage that AA reports throughout February 2025 to November 2026 (GPQA, Humanity's Last Exam, SciCode, MMLU-Pro and LiveCodeBench). It covers \fbFam{} families but has only \fbAdv{} advances at monthly frequency, with a rival share of \fbRival{} percent, \fbRate{} displacements a year and a Weibull step shape of \fbWeib{}: consistent with the AA ladders, but too short to be informative on its own.
\item \emph{Construction.} The version rule detects every one of the \vbDoc{} index versions that AA documented in 2026 within two days. A hand check of \famAuditN{} merged families found \famError{} error, since corrected. Chaining error, the remaining thresholds and alternative definitions of entry leave the conclusions unchanged (Appendix Table~\ref{tab:grid}).
\end{itemize}

\paragraph{Limits.} We observe when labs list models and the prices they post, whereas how long a model was in development and whether it was held back after completion remain unobserved. The frontier covers text models selected and scored by AA; scores can respond to a change in the evaluation battery or to developers' efforts to improve performance on familiar tests \citep{Singh2025}, and agreement with other leaderboards is stronger for broad measures than for coding. OpenRouter measures demand on one API marketplace, and the Ramp analysis covers five vendors. Finally, there are \nCompAdv{} advances on the composite, \rbGainN{} gains of first place in the re-base design and \efTreatedLabs{} labs ever treated in the event study, sample sizes that limit precision.

A follow-up could evaluate frozen model versions on new, private tasks with comparable reasoning budgets and tool access, and rebuild the frontier separately from public and held-out scores. To test responses to competitors, usage and transaction prices from additional providers would broaden the demand measures. Development milestones would help distinguish faster research from an earlier public release.

%% file: tables/tab_keyresults.tex
\begin{table}[tbp]\centering\footnotesize
\resizebox{\textwidth}{!}{%
\begin{tabular}{lccc}
\toprule
\textbf{Result} & \textbf{Independent information} & \textbf{Estimate} & \textbf{Interval or test}\\
\midrule
Steps: Weibull shape, release events & 120 events, 19 labs & 1.21 & [1.05, 1.41] event bootstrap \\
Displacements per year, composite & 14 displacements, 4 labs & 4.9 & [2.7, 8.3] exact Poisson \\
Rival share, all ladders (\%) & 280 advances, 19 labs & 62 & [50, 95] lab-cluster \\
Rival share, top frontier (\%) & 168 advances, 11 labs & 55 & [43, 95] lab-cluster \\
Rival share, stratified ladders (\%) & 112 advances, 17 labs & 86 & [79, 97] lab-cluster \\
Gaining first place via a re-base: log share & 6 events, 17 labs & $-$0.09 & [$-$0.38, 0.21] \\
Taking the lead (event study): log share & 17 events, 20 labs & 0.00 & s.e.\ 0.16 \\
Overtake: lists any model (pp) & 76 events, 16 treated labs & $-$3.2 & WCB $p=0.19$ \\
Overtake: cuts a price (pp) & 76 events & $-$1.4 & MDE 2.3 pp \\
\bottomrule
\end{tabular}}
\caption[Key results and the information behind them]{Key results and the information behind them. {\small Independent information counts events and the labs that generate them; the ladders repeat observations of the same labs, so the number of labs bounds the effective sample. Lab-cluster intervals resample arriving labs (Appendix Table~\ref{tab:cluster}); WCB: wild cluster bootstrap with labs as clusters; MDE: minimum detectable effect at 80\% power.}}\label{tab:keyresults}
\end{table}

%% file: sections/conclusion.tex
\section{Conclusion}\label{sec:concl}

This paper asks whether a capability lead at the AI frontier is worth anything. Measured within index versions and validated against independent leaderboards, leads are small and short-lived: steps show no evidence of heavy tails, and the leading lab changes several times a year. Such leads also appear to be worth little in demand. Usage on OpenRouter follows proximity to the frontier gradually, and no design finds a premium for first place, including AA re-bases and LMArena re-estimations that move ranks without changing the models; the most precise designs exclude a large premium, although a modest one remains possible. Labs that lose the lead do not race to regain it in their public releases, and we detect no price response. Rivals supply most frontier progress where many labs compete, and on the top frontier own improvements and rival advances are about equally important.

A step-by-step model with logit demand connects these facts. What separates the escape-competition world of the textbook quality ladder from the one observed here is a single parameter, how sharply demand responds to a step in quality. At the AI frontier that response is smooth, so a lead carries little extra reward and overtaken labs have no special reason to race. The model leaves one fact unexplained: leaders far ahead rarely move the frontier at all. Strategic release timing is a natural candidate, but testing it requires data on finished models before their release.

Within the limits set out in Section~\ref{sec:robust}, chiefly that the frontier is a benchmark frontier and demand is observed on one marketplace, two implications follow. For growth theory, the technological counterparts of quality-ladder parameters can be measured directly, and at the AI frontier the link from technological displacement to market reallocation, which the theory assumes, is weak. For the economics of AI markets, the race to the top of the leaderboard is less a race for the market than it appears. A structural model in which labs choose research effort and release timing, estimated with usage and prices beyond OpenRouter, is the natural next step.

%% file: sections/appendix.tex
\section{Additional Tables and Figures}\label{app:tables}

This appendix collects the supplementary tables and figures cited in the main text, in order of first citation where possible: the composite advances, the first-place designs and dependence-robust inference, hazards by position, the chaining-free scale, demand around leadership changes, and the robustness checks of Section~\ref{sec:robust}. Figures for Appendix~\ref{app:more} and the calibration appear with those sections.

\input{\tabpath/tab_composite_events}

\input{\tabpath/tab_rebase}

\input{\tabpath/tab_firstplace}

\input{\tabpath/tab_cluster}

\input{\tabpath/tab_escape}

\begin{figure}[tbp]\centering
\includegraphics[width=\textwidth]{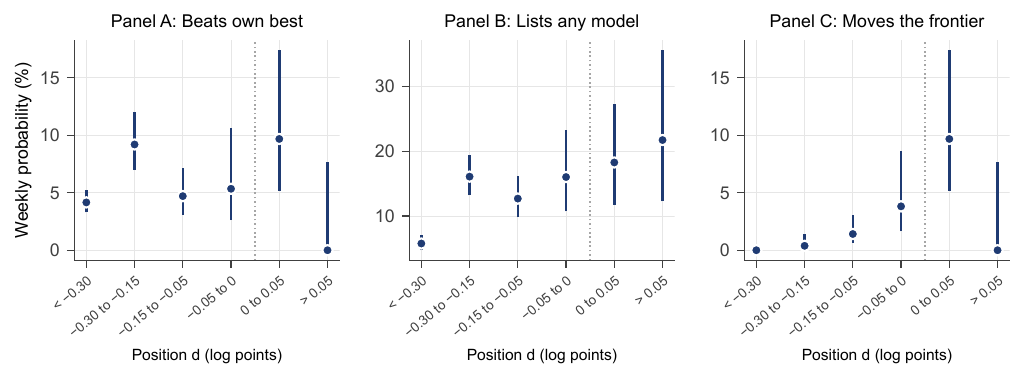}
\caption[Weekly hazards by position relative to the frontier (composite ladder)]{Weekly hazards by position relative to the frontier (composite ladder). {\small Share of contender lab-weeks in which the lab lists a model above its own best (left), lists any model (middle) or moves the frontier (right), by the lab's position $d$ at the start of the week; bins from left: far laggard, laggard, close follower, neck-and-neck follower, neck-and-neck leader, clear leader (dotted line at $d=0$). \nPanelLW{} lab-weeks. Bars are 95 percent Wilson intervals.}}\label{fig:escape}
\end{figure}

\begin{figure}[tbp]\centering
\includegraphics[width=\textwidth]{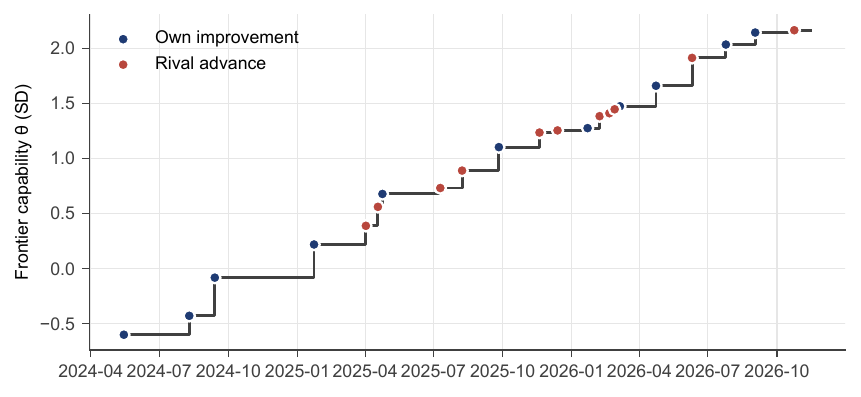}
\caption[The capability frontier on the chaining-free scale]{The capability frontier on the chaining-free scale. {\small Frontier of the IRT capability $\theta$ (standard deviations of the cross-section of model families), by arrival day. Markers are advances; blue marks own improvements, red rival advances.}}\label{fig:irt}
\end{figure}

\begin{figure}[tbp]\centering
\includegraphics[width=0.85\textwidth]{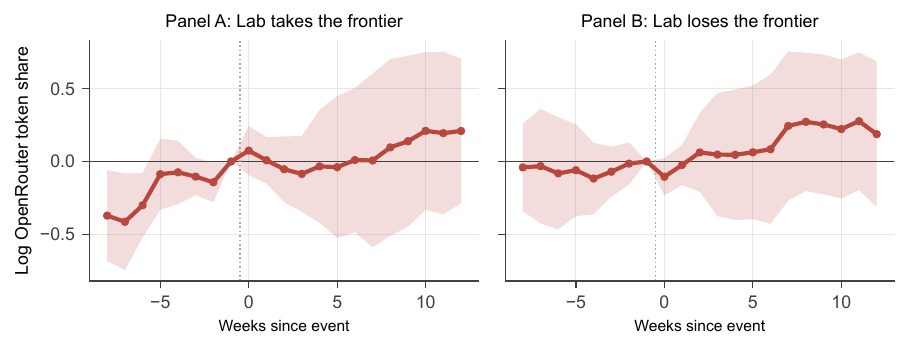}
\caption[OpenRouter token share around changes of the composite frontier]{OpenRouter token share around changes of the composite frontier. {\small Event-time coefficients for the log OpenRouter token share of the lab that takes (left) or loses (right) the composite frontier, relative to other contender labs, with 95 percent confidence bands; week $-1$ is the reference. Because a new model often reaches OpenRouter a few days before AA lists it, week $-1$ can already contain launch traffic; Table~\ref{tab:openrouter} also reports estimates relative to weeks $-3$ and $-2$.}}\label{fig:orevent}
\end{figure}

\input{\tabpath/tab_units}

\input{\tabpath/tab_robust}

\input{\tabpath/tab_lines_appendix}

\input{\tabpath/tab_escape_appendix}

\input{\tabpath/tab_grid}

\input{\tabpath/tab_power}

\input{\tabpath/tab_irtchecks}

\input{\tabpath/tab_accel}

\input{\tabpath/tab_demand_alt}

\input{\tabpath/tab_versions}

\input{\tabpath/tab_budget}

\input{\tabpath/tab_pricebins}

\input{\tabpath/tab_margins}

\input{\tabpath/tab_holdback}

\section{The Step-by-Step Model with Smooth Demand}\label{app:model}

This appendix proves the properties of the incentive function used in Section~\ref{sec:model}. Let $s(d) = 1/(1+e^{-\kappa d})$ with $\kappa > 0$ and $G(d) = s(d+\lambda) - s(d)$ with $\lambda > 0$.

\paragraph{Symmetry.} Since $s(-d) = 1 - s(d)$,
\[
G(-\lambda - d) = s(-d) - s(-\lambda - d) = [1 - s(d)] - [1 - s(d+\lambda)] = G(d).
\]
So $G$ is symmetric around $d^\ast = -\lambda/2$.

\paragraph{Single peak.} $G(d) = \int_d^{d+\lambda} s'(u)\,du$, and $s'(u) = \kappa s(u)[1-s(u)]$ is symmetric around zero and strictly decreasing in $|u|$. Then $G'(d) = s'(d+\lambda) - s'(d)$, which is positive when $|d+\lambda| < |d|$, that is when $d < -\lambda/2$, and negative when $d > -\lambda/2$. $G$ therefore rises up to $d^\ast$ and falls after it.

\paragraph{Prediction (i).} For a lead $d > 0$, the follower's incentive is $G(-d) = G(d - \lambda)$ by symmetry. The distance of $d-\lambda$ from $d^\ast$ is $|d - \lambda/2| < d + \lambda/2$, the distance of $d$ from $d^\ast$, so $G(-d) > G(d)$. With $N-1$ followers and rates proportional to $G$, the probability that the next advance is a rival's is $(N-1)G(-d)/[(N-1)G(-d) + G(d)]$, which exceeds $(N-1)/N$ and rises with $N$. As $\kappa\lambda \to 0$, $G(-d)/G(d) \to 1$, so the share tends to $(N-1)/N$ regardless of the gap.

\paragraph{Prediction (ii).} For $d > 0$, $G'(d) < 0$, and $G(d) \le \lambda s'(d) = \lambda \kappa s(d)[1-s(d)] \to 0$ as $d \to \infty$.

\paragraph{Prediction (iii).} A leader ahead by $d \in (0, \lambda)$ that is overtaken by a one-step advance has gap $d - \lambda$ and incentive $G(d - \lambda) = G(-d) > G(d)$. A follower at $d \in (-\lambda/2, 0]$ overtaken by a third lab has gap $d - \lambda$ and incentive $G(-d) \le G(d)$. As $\kappa \to \infty$, $s$ tends to the step function (with $s(0) = 1/2$): $G(d) \to 0$ for $d > 0$, $G(d) \to 1$ for $-\lambda < d < 0$, and the displaced leader's incentive jumps from zero to one. As $\kappa\lambda \to 0$, $G(-d) - G(d) \to 0$ relative to $G(d)$.

\paragraph{Calibration.} The numbers in Section~\ref{sec:model} set $\kappa$ to the OpenRouter slope of the log share in position (Table~\ref{tab:openrouter}) and $\lambda$ to the mean composite step. The response is $[G(-\lambda/2) - G(\lambda/2)]/G(\lambda/2)$, and the coasting measure is $1 - G(0.10)/G(0)$.

\section{Construction Details}\label{app:construction}

\paragraph{Version detection.} Captures are ordered in time. A new version starts at capture $p$ if the index field name differs from that of capture $p-1$, or if at least five models are scored in both captures, the median change of their log scores exceeds 0.01 in absolute value, and more than half of them move by more than 0.005. For component evaluations (logit scale) the thresholds are 0.05 and 0.025, and for Elo fields 5 and 2.5 points. Composite-based subsets (open, closed and price tiers) inherit the composite's versions.

\paragraph{Linking.} For adjacent versions $s-1$ and $s$ with at least five common models, $y_s = a_s + b_s y_{s-1}$ with $b_s = \mathrm{sd}(y_s)/\mathrm{sd}(y_{s-1})$ and $a_s = \bar y_s - b_s \bar y_{s-1}$ on the common models; with fewer common models, $b_s = 1$ and $a_s$ is the median difference. Maps are composed to move any score to any version. A step measured on version $s$ is re-expressed on the final version $S$ by multiplying it by $\prod_{k=s+1}^{S} b_k$.

\paragraph{Arrival and frontier.} Models are processed in order of arrival day. On each arrival day the version in force is that of the arriving models' first captures. The frontier before the arrival is the maximum, over models that arrived earlier, of their median score on that version, or of their score mapped from their nearest observed version if they are not scored on it. If the best arriving model exceeds this frontier, an advance is recorded with the arriving model's lab and the lab of the previous frontier model. Several models arriving on the same day count as one event, credited to the best of them.

\paragraph{Weekly panel.} Weeks start on Mondays. For each lab and week, the lab's best score is computed over its models that arrived before the week, on the version in force at the start of the week. The outcomes compare the lab's models arriving during the week with that best score and with the frontier. Contenders are labs whose best score came within 0.30 log points of the frontier in some week.

\paragraph{Model families.} A parenthetical qualifier is dropped from a model name when every comma-separated part of it names an effort level (max, xhigh, high, medium, low, minimal), a reasoning mode (reasoning, non-reasoning, thinking, adaptive reasoning), a token budget or a fallback setting; a trailing ``Reasoning'' is dropped as well. A trailing ``Thinking'' is kept, because names such as ``Kimi K2 Thinking'' denote separate releases (Section~\ref{sec:robust}). The family identifier is the lab together with the remaining name. A family's score in a capture is the maximum over its variants, so a high-effort variant listed after the family's first variant raises the family's score without counting as a new arrival.

\paragraph{External timing.} Official release dates are AA's release-date field. OpenRouter first availability is the first week with positive token usage of any OpenRouter model that an AA--OpenRouter name crosswalk assigns to the family, plus six days. OpenRouter often reports usage under dated identifiers (for example \texttt{openai/gpt-5-2025-08-07}), so the match uses the listed slug, the permanent slug and their undated bases. External dates are used only when they precede the first AA listing, and never before the first capture.

\paragraph{Code and data.} \sloppy Scripts \texttt{01\_build\_lines.py} to \texttt{25\_steps\_dedup\_fixed\_evals.py}, run in order by \texttt{00\_run\_all.py} in the replication package rebuild every number, table and figure from the archived captures, the Epoch file, the LMArena dataset and the OpenRouter rankings archive. Setting the environment variable \texttt{QL\_UNIT=variant} reruns scripts 01--04 at the variant level.\par\fussy

\section{Data and Code Availability}\label{app:availability}

\paragraph{Sources.} The analysis uses six public sources:
\begin{itemize}
\item Artificial Analysis model leaderboards, as captured by the Internet Archive's Wayback Machine (daily captures, January 2024--\archiveEndMonth{});
\item the Epoch AI Capabilities Index (CC BY 4.0);
\item the LMArena leaderboard dataset on Hugging Face;
\item the public OpenRouter model rankings, as archived;
\item an AA--OpenRouter model-name crosswalk built from the archived pages; and
\item the Ramp AI Index of business AI adoption by vendor (public page, snapshot of 19 November 2026).
\end{itemize}

\paragraph{Replication package.} The package contains the collection and parsing code, all analysis scripts (\texttt{01\_build\_lines.py} to \texttt{25\_steps\_dedup\_fixed\_evals.py}, run in order by \texttt{00\_run\_all.py}), the hand-coded family audit, and the derived ladder, event, spell and panel files from which every number, table and figure is generated. Redistribution of raw page captures and of any field-level data from Artificial Analysis or OpenRouter is subject to those providers' terms of use. Where redistribution is not permitted, the package provides the capture identifiers and the code to retrieve and rebuild them.

%% file: tables/tab_composite_events.tex
\begin{table}[htbp]\centering\scriptsize
\begin{tabular}{llllccl}
\toprule
\textbf{Arrival} & \textbf{Model} & \textbf{Lab} & \textbf{Previous leader} & \textbf{Step} & \textbf{Months} & \textbf{Type}\\
\midrule
2024-05-15 & GPT-4o (May '24) & OpenAI & OpenAI & 0.049 & 1.9 & internal \\
2024-09-13 & o1-preview & OpenAI & OpenAI & 0.096 & 3.8 & internal \\
2025-01-23 & o1 & OpenAI & OpenAI & 0.060 & 2.4 & internal \\
2025-04-02 & Gemini 2.5 Pro Preview (Mar' 25) & Google & OpenAI & 0.050 & 2.0 & external \\
2025-04-18 & o4-mini & OpenAI & Google & 0.014 & 0.6 & external \\
2025-04-24 & o3 & OpenAI & OpenAI & 0.002 & 0.1 & internal \\
2025-06-07 & Gemini 2.5 Pro & Google & OpenAI & 0.007 & 0.3 & external \\
2025-07-10 & Grok 4 & xAI & Google & 0.037 & 1.5 & external \\
2025-08-08 & GPT-5 & OpenAI & xAI & 0.021 & 0.8 & external \\
2025-09-26 & GPT-5 Codex & OpenAI & OpenAI & 0.000 & 0.0 & internal \\
2025-11-15 & GPT-5.1 & OpenAI & OpenAI & 0.018 & 0.7 & internal \\
2025-11-19 & Gemini 3 Pro Preview & Google & OpenAI & 0.044 & 1.8 & external \\
2026-02-07 & Claude Opus 4.6 & Anthropic & OpenAI & 0.033 & 1.3 & external \\
2026-02-20 & Gemini 3.1 Pro Preview & Google & Anthropic & 0.077 & 3.1 & external \\
2026-04-18 & Claude Opus 4.7 & Anthropic & Google & 0.002 & 0.1 & external \\
2026-04-23 & GPT-5.5 & OpenAI & Anthropic & 0.050 & 2.0 & external \\
2026-05-29 & Claude Opus 4.8 & Anthropic & OpenAI & 0.020 & 0.8 & external \\
2026-06-10 & Claude Fable 5 & Anthropic & Anthropic & 0.055 & 2.2 & internal \\
2026-07-25 & Claude Opus 5 & Anthropic & Anthropic & 0.014 & 0.5 & internal \\
2026-09-02 & Claude Fable 5.1 & Anthropic & Anthropic & 0.040 & 1.6 & internal \\
2026-09-23 & Claude Opus 5.5 & Anthropic & Anthropic & 0.077 & 3.1 & internal \\
2026-10-29 & Gemini 4 Carbon & Google & Anthropic & 0.015 & 0.6 & external \\
2026-11-10 & Claude Fable 5.2 & Anthropic & Google & 0.073 & 2.9 & external \\
\bottomrule
\end{tabular}
\caption[Frontier advances on the AA Intelligence Index]{Frontier advances on the AA Intelligence Index. {\small Step: increase of the frontier in log index points on the index version in force on the arrival day. Months: step divided by the average within-version growth rate of the frontier (0.30 log points per year), times 12. Type: \emph{internal} if the arriving model's lab already held the frontier (own-product improvement), \emph{external} if another established lab did (business stealing), \emph{entrant} if a lab whose first AA listing or model release is less than 365 days old did. Model: family name (reasoning-effort variants merged). Every advance strictly exceeds the previous frontier; steps below 0.0005 log points (the smallest is 0.00015) print as 0.000, and Appendix Table~\ref{tab:grid} (Panel E) shows that dropping small steps leaves the results unchanged.}}\label{tab:events}
\end{table}

%% file: tables/tab_rebase.tex
\begin{table}[tbp]\centering\footnotesize
\begin{tabular}{lccc}
\toprule
 & \textbf{Change in log share} & \textbf{95\% CI} & \textbf{Permutation $p$}\\
\midrule
Gains first place (6 events) & $-$0.09 (0.15) & [$-$0.38, 0.21] & 0.71 \\
Loses first place (7 events) & $-$0.03 (0.35) & [$-$0.71, 0.66] & 0.90 \\
Position shock (per log point) & 0.22 (1.05) & [$-$1.84, 2.27] & 0.90 \\
Rank shock (per rank higher) & $-$0.09 (0.06) & [$-$0.20, 0.02] & 0.18 \\
\bottomrule
\end{tabular}
\caption[Is first place worth demand? Leaderboard changes caused by index re-bases]{Is first place worth demand? Leaderboard changes caused by index re-bases. {\small Each observation is a contender lab at one of 14 level-shifting breaks (re-bases and minor adjustments) of the AA composite index with OpenRouter coverage (116 lab-re-base observations, 17 labs). The re-base re-scores the models listed before it; the shock is the resulting change in the lab's position (best score minus best other lab, log points), its rank, or first place. Outcome: change in the lab's log share of OpenRouter tokens between weeks $-4$ to $-1$ and $+1$ to $+4$, excluding the re-base week. Regressions with re-base fixed effects and the change in the number of models the lab listed on AA; standard errors clustered by lab; permutation $p$ reshuffles shocks across labs within re-bases (2,000 draws). There is one fewer gain than loss because at the re-base of 2024-04-11 two labs were tied for first place before the re-base and the re-base broke the tie, so one lab lost first place while the other kept it.}}\label{tab:rebase}
\end{table}

%% file: tables/tab_firstplace.tex
\begin{table}[tbp]\centering\scriptsize
\resizebox{\textwidth}{!}{%
\begin{tabular}{lcccl}
\toprule
\textbf{Design} & \textbf{Information} & \textbf{Estimate} & \textbf{95\% CI} & \textbf{Notes}\\
\midrule
\multicolumn{5}{l}{\emph{Total effect of a public re-scoring (models unchanged)}} \\
AA re-base moves first place & 6 switches, 14 index breaks & $-$0.09 (0.15) & [$-$0.38, 0.21] & sign test 2/6; placebo dates $-$0.74 to 0.24 \\
LMArena re-estimation, one rank higher & 76 rank changes, 9 labs & $-$0.062 (0.022) & [$-$0.10, $-$0.02] & permutation $p=0.08$ \\
\midrule
\multicolumn{5}{l}{\emph{Associations: taking or holding first place}} \\
Taking the AA lead with a new model & 17 events, 20 labs & 0.00 (0.16) & [$-$0.31, 0.31] & lab and week FE \\
Holding first place, given position & 115 weeks, 20 labs & $-$0.38 (0.28) & [$-$0.93, 0.16] & lab and week FE \\
Enterprise adoption (Ramp), first place last month & 132 vendor-months, 5 vendors & $-$0.064 (0.071) & [$-$0.20, 0.08] & no Google; five vendors \\
\bottomrule
\end{tabular}}
\caption[What is first place worth? All designs]{What is first place worth? All designs. {\small Outcomes: change in a lab's log share of OpenRouter tokens (rows 1--4) and in the log share of US businesses on Ramp paying the vendor (row 5). Re-base row from Appendix Table~\ref{tab:rebase}; sign test: first-place gains in which the new leader's share rose relative to the other contenders at the same re-base; placebo dates move each re-base 8 or 12 weeks while keeping its shocks. LMArena row: effect of a one-rank improvement in a lab's best rank among the models listed in two consecutive weeks, so that only re-estimated ratings move it; week fixed effects, clustered by lab. Ramp row: monthly change in log adoption on the vendor's share of the previous month as composite leader, with vendor and month fixed effects and heteroskedasticity-robust standard errors; with five vendors the interval is indicative only. Rows 3--4 from Table~\ref{tab:openrouter}.}}\label{tab:firstplace}
\end{table}

%% file: tables/tab_cluster.tex
\begin{table}[tbp]\centering\small
\begin{tabular}{lccc}
\toprule
\textbf{Statistic} & \textbf{Estimate} & \textbf{Lab-cluster 95\% CI} & \textbf{Quarter-block 95\% CI}\\
\midrule
Rival share, all ladders (\%) & 62 & [50, 95] & [49, 74] \\
Rival share, composite (\%) & 52 & [27, 100] & [22, 83] \\
Displacements per year, all ladders & 4.4 & [3.4, 7.0] & [3.2, 5.8] \\
Displacements per year, composite & 4.9 & [3.0, 12.6] & [2.6, 8.1] \\
\bottomrule
\end{tabular}
\caption[Inference allowing for dependence across ladders]{Inference allowing for dependence across ladders. {\small Bootstrap intervals (1,000 draws). Lab cluster: labs are resampled with replacement and every advance (by the arriving lab) and every spell (by the leading lab) of a drawn lab enters, on all ladders. Quarter block: calendar quarters are resampled and every advance and spell starting in a drawn quarter enters, on all ladders. Both keep together the observations that one release generates on several ladders.}}\label{tab:cluster}
\end{table}

%% file: tables/tab_escape.tex
\begin{table}[tbp]\centering\footnotesize
\begin{tabular}{lccc}
\toprule
 & \textbf{Beats own best} & \textbf{Lists any model} & \textbf{Moves the frontier}\\
\midrule
Close follower, $d\in(-0.15,-0.05]$ & $-9.0$ & $-8.2$ & $-0.2$ \\
 & (1.1) & (2.5) & (0.7) \\
Neck-and-neck follower, $d\in(-0.05,0]$ & $-13.9$ & $-7.6$ & $-0.2$ \\
 & (2.0) & (4.5) & (1.8) \\
Neck-and-neck leader, $d\in(0,0.05]$ & $-12.0$ & $-8.3$ & $4.5$ \\
 & (3.8) & (4.7) & (4.3) \\
Clear leader, $d>0.05$ & $-23.5$ & $-2.7$ & $-5.7$ \\
 & (2.4) & (10.4) & (1.9) \\
\midrule
Quadratic, lab FE: $d$ & $-66.4$ & $-0.4$ & $-2.0$ \\
 & (17.6) & (36.6) & (15.8) \\
\quad $d^2$ & $-12.7$ & $69.9$ & $-20.7$ \\
 & (57.5) & (106.8) & (31.2) \\
\quad Lind--Mehlum $t$ (inverted U) & $-2.73$ & $-1.30$ & $0.40$ \\
Leader weeks only: lead $d$ & $-56.2$ & $13.5$ & $-56.2$ \\
 & (28.4) & (58.5) & (28.4) \\
Follower weeks, lab FE: gap $F-B$ & $68.0$ & $31.0$ & $-4.3$ \\
 & (9.0) & (16.1) & (5.1) \\
\midrule
Lab-weeks (window) & 1,217 & 1,217 & 1,217 \\
Mean of outcome (window, \%) & 6.9 & 15.3 & 1.8 \\
\bottomrule
\end{tabular}
\caption[Escape competition: weekly hazards by distance to the frontier (composite ladder)]{Escape competition: weekly hazards by distance to the frontier (composite ladder). {\small Linear probability models on the lab $\times$ week panel of the composite ladder, restricted to the contest window $d>-0.30$, where $d$ is the lab's best score minus the best score of all other labs (log index points, version in force at the start of the week). Contenders are labs that came within 0.30 of the frontier at some point. Bin rows: coefficients relative to laggards with $d\in(-0.30,-0.15]$, with lab and calendar-quarter fixed effects. Quadratic rows add lab and quarter fixed effects; the Lind--Mehlum statistic is the smaller of the two end-point slope $t$ statistics with the sign required by an inverted U (values above 1.645 reject a monotone or U shape at 5\%). Leader rows: weeks in which the lab holds the frontier, HAC (4 lags) standard errors; for the leader, beating its own best and moving the frontier are the same event, so the two columns coincide. Other standard errors are clustered by lab. Coefficients in percentage points (slopes: percentage points per log point); standard errors in parentheses.}}\label{tab:escape}
\end{table}

%% file: tables/tab_units.tex
\begin{table}[tbp]\centering\small
\begin{tabular}{lcc}
\toprule
 & \textbf{Families (baseline)} & \textbf{Variants}\\
\midrule
Composite advances & 23 & 24 \\
All advances & 280 & 285 \\
Rival share, all ladders (\%) & 62 & 60 \\
Rival share, composite (\%) & 52 & 49 \\
Displacements per year, composite & 4.9 & 4.9 \\
Growth without rival advances (\% of baseline) & 52 & 53 \\
\bottomrule
\end{tabular}
\caption[Model families versus reasoning-effort variants]{Model families versus reasoning-effort variants. {\small Families merge the reasoning-effort and serving variants of one release (866 variants into 586 families); a family's score is its best variant's. The variant column treats every listed variant as a separate model, so that a later-listed high-effort setting of a release can count as an advance.}}\label{tab:units}
\end{table}

%% file: tables/tab_robust.tex
\begin{table}[tbp]\centering\scriptsize
\resizebox{\textwidth}{!}{%
\begin{tabular}{llccccccc}
\toprule
\textbf{Ladder} & \textbf{Unit} & \textbf{Adv.} & \textbf{Adv./yr} & \textbf{Rival (\%)} & \textbf{Displ./yr} & \textbf{Tenure (d)} & \textbf{Vuong} & \textbf{Weibull}\\
\midrule
AA composite, first AA listing (baseline) & log index & 23 & 8.1 & 52 & 4.9 & 74 & $-$3.39 & 1.12 \\
AA composite, official release date & log index & 23 & 8.1 & 76 & 5.3 & 69 & $-$0.33 & 0.83 \\
AA composite, first OpenRouter availability & log index & 17 & 6.0 & 77 & 4.2 & 86 & $-$1.30 & 1.25 \\
AA composite, earliest public date & log index & 18 & 6.4 & 80 & 4.9 & 74 & 0.32 & 1.01 \\
\midrule
AA evaluations, IRT capability $\theta$ & SD & 22 & 7.8 & 41 & 3.9 & 94 & 0.04 & 1.31 \\
\midrule
Epoch Capabilities Index & ECI points & 23 & 6.2 & 67 & 3.5 & 104 & 1.99 & 1.06 \\
LMArena text (style control) & Elo (overall) & 10 & 4.5 & 42 & 2.3 & 161 & $-$0.39 & 1.08 \\
LMArena WebDev & Elo (overall) & 13 & 13.0 & 51 & 6.0 & 61 & 1.83 & 1.74 \\
\bottomrule
\end{tabular}}
\caption[Timing, a chaining-free AA scale, and external ladders]{Timing, a chaining-free AA scale, and external ladders. {\small Each row repeats the main statistics on one ladder. Rival: share of cumulative progress from external and entrant advances. Displacements per year and mean tenure as in Table~\ref{tab:tenure}. Vuong: lognormal versus exponential step distribution (negative favors the exponential). Weibull: shape of the step distribution (above 1 thinner-tailed than the exponential). Epoch ECI: one score per model, dated by release date. LMArena: dated publishes of the public leaderboard (Hugging Face dataset \texttt{lmarena-ai/leaderboard-dataset}, ``overall'' category); a model's rating is its median over publishes and its arrival is its first publish. Timing rows: AA composite with arrival at the official release date, at the end of the first week with OpenRouter usage, or at the earlier of the two, whenever that precedes the first AA listing (models listed on the first capture keep their listing date). IRT row: frontier of the factor-analytic capability $\theta$ estimated from AA component evaluations (Section~\ref{sec:irt}), which needs no chaining across index versions.}}\label{tab:robust}
\end{table}

%% file: tables/tab_lines_appendix.tex
\begin{table}[tbp]\centering\scriptsize
\begin{tabular}{lcccccccc}
\toprule
\textbf{Ladder} & \textbf{Adv.} & \textbf{Int.\ (\%)} & \textbf{Ext.\ (\%)} & \textbf{Ent.\ (\%)} & \textbf{$z$/yr} & \textbf{$\tau$/yr} & \textbf{CV} & \textbf{Top-20\%}\\
\midrule
Intelligence Index (composite) & 23 & 48 & 52 & 0 & 3.5 & 4.6 & 0.74 & 45 \\
Coding Index & 12 & 6 & 94 & 0 & 0.6 & 6.3 & 0.53 & 45 \\
Math Index & 7 & 46 & 54 & 0 & 1.2 & 2.9 & 1.28 & 82 \\
Agentic Index & 13 & 3 & 97 & 0 & 0.9 & 11.0 & 0.99 & 55 \\
Composite, open weights & 24 & 9 & 55 & 36 & 0.7 & 7.8 & 1.13 & 53 \\
Composite, closed weights & 23 & 48 & 52 & 0 & 3.5 & 4.6 & 0.74 & 45 \\
Composite, price $\le$ \$0.25 & 16 & 9 & 52 & 39 & 1.1 & 4.6 & 0.89 & 57 \\
Composite, price $\le$ \$1 & 24 & 11 & 79 & 10 & 1.4 & 7.1 & 0.72 & 43 \\
Composite, price $\le$ \$4 & 27 & 9 & 77 & 14 & 1.4 & 8.1 & 0.91 & 51 \\
Composite, price $\le$ \$16 & 21 & 29 & 71 & 0 & 1.8 & 5.7 & 0.75 & 48 \\
GPQA Diamond & 13 & 29 & 71 & 0 & 1.7 & 3.8 & 0.72 & 45 \\
MMLU-Pro & 4 & 13 & 87 & 0 & 1.1 & 3.4 & 0.40 & 38 \\
Humanity's Last Exam & 13 & 30 & 70 & 0 & 2.3 & 5.2 & 0.65 & 44 \\
LiveCodeBench & 5 & 74 & 26 & 0 & 4.5 & 1.1 & 0.34 & 26 \\
SciCode & 9 & 49 & 51 & 0 & 2.3 & 2.9 & 0.81 & 49 \\
AIME 2025 & 4 & 95 & 5 & 0 & 6.6 & 2.2 & 1.32 & 74 \\
MATH-500 & 4 & 100 & 0 & 0 & 5.2 & 0.0 & 0.33 & 31 \\
IFBench & 4 & 34 & 32 & 35 & 2.4 & 2.4 & 0.56 & 35 \\
AA-LCR & 3 & 87 & 13 & 0 & 1.8 & 0.9 & 1.37 & 86 \\
$\tau^2$-Bench & 6 & 52 & 2 & 47 & 1.3 & 6.4 & 1.06 & 65 \\
Terminal-Bench Hard & 9 & 35 & 65 & 0 & 3.2 & 6.4 & 0.52 & 37 \\
CritPt & 9 & 21 & 79 & 0 & 2.9 & 5.8 & 0.77 & 44 \\
AA-Omniscience accuracy & 4 & 8 & 92 & 0 & 1.1 & 3.3 & 0.96 & 55 \\
Arena Elo (AA field) & 3 & 74 & 26 & 0 & 2.1 & 1.1 & 0.37 & 48 \\
\bottomrule
\end{tabular}
\caption[Ladder-level results]{Ladder-level results. {\small Int., Ext., Ent.: shares of the ladder's cumulative progress by advance type. $z$: own-improvement arrivals per year; $\tau$: business-stealing arrivals (external plus entrant) per year, over the ladder's span. CV and Top-20\% as in Table~\ref{tab:steps}. The closed-weights ladder coincides with the composite because every composite leader was a closed-weights model.}}\label{tab:lines}
\end{table}

%% file: tables/tab_escape_appendix.tex
\begin{table}[tbp]\centering\scriptsize
\resizebox{\textwidth}{!}{%
\begin{tabular}{lccccc}
\toprule
\textbf{Ladder} & \textbf{LM $t$: own best} & \textbf{LM $t$: any model} & \textbf{LM $t$: frontier} & \textbf{Leader slope in lead} & \textbf{Follower slope in gap}\\
\midrule
Intelligence Index (composite) & $-$2.73 & $-$1.30 & 0.40 & $-56.2$ (28.4) & $68.0$ (9.0) \\
Coding Index & $-$0.26 & $-$1.08 & 1.69 & $-5.0$ (9.4) & $32.6$ (24.2) \\
Composite, open weights & $-$1.76 & $-$1.30 & $-$1.14 & $-5.6$ (6.0) & $34.7$ (11.5) \\
Composite, closed weights & 0.15 & $-$0.20 & 1.14 & $-47.4$ (20.7) & $44.2$ (14.2) \\
\bottomrule
\end{tabular}}
\caption[Escape-competition tests on other daily ladders]{Escape-competition tests on other daily ladders. {\small Lind--Mehlum statistics from the quadratic lab-FE specifications of Table~\ref{tab:escape} for each ladder and outcome. Leader and follower slopes refer to the own-best outcome, in percentage points per log point. Standard errors in parentheses.}}\label{tab:escape_app}
\end{table}

%% file: tables/tab_grid.tex
\begin{table}[tbp]\centering\footnotesize
\resizebox{\textwidth}{!}{%
\begin{tabular}{lccc}
\toprule
\textbf{Threshold} & \textbf{(1)} & \textbf{(2)} & \textbf{(3)}\\
\midrule
\multicolumn{4}{l}{\emph{Panel A. Calibration: leveled cutoff $\delta$ (log points)}} \\
\emph{Value} & \emph{Leveled share (\%)} & \emph{Growth without rival advances (\% of baseline)} & \emph{Leader advances per year, unleveled} \\
0.025 & 48 & 50 & 1.86 \\
0.05 (baseline) & 73 & 52 & 0.00 \\
0.075 & 92 & 49 & 0.00 \\
0.1 & 98 & 46 & 0.00 \\
\midrule
\multicolumn{4}{l}{\emph{Panel B. Escape competition: contest window (log points)}} \\
\emph{Value} & \emph{Lind--Mehlum $t$ (own best, lab FE)} & \emph{Lab-weeks} &  \\
0.15 & $-$0.46 & 695 &  \\
0.2 & $-$4.11 & 926 &  \\
0.3 (baseline) & $-$2.73 & 1,217 &  \\
\midrule
\multicolumn{4}{l}{\emph{Panel C. Event study: treated / control cutoffs (log points)}} \\
\emph{Value} & \emph{Effect on listing, weeks 0--8 (pp)} & \emph{Standard error (pp)} & \emph{Treated lab-events} \\
$-$0.025 / $-$0.15 & $-$1.4 & 1.7 & 85 \\
$-$0.05 / $-$0.15 (baseline) & $-$3.2 & 2.0 & 129 \\
$-$0.1 / $-$0.15 & $-$3.9 & 2.0 & 203 \\
$-$0.05 / $-$0.1 & $-$3.1 & 2.2 & 129 \\
$-$0.05 / $-$0.3 & $-$4.2 & 2.1 & 129 \\
\midrule
\multicolumn{4}{l}{\emph{Panel D. Decomposition: entrant window (days)}} \\
\emph{Value} & \emph{Rival share (\%)} & \emph{Entrant share (\%)} &  \\
180 & 62 & 3 &  \\
365 (baseline) & 62 & 8 &  \\
730 & 62 & 17 &  \\
\midrule
\multicolumn{4}{l}{\emph{Panel E. Decomposition: minimum step (share of the ladder's mean step)}} \\
\emph{Value} & \emph{Rival share (\%)} & \emph{Advances} &  \\
0.0 & 62 & 280 &  \\
0.1 & 62 & 264 &  \\
0.25 & 61 & 234 &  \\
0.5 & 61 & 193 &  \\
\bottomrule
\end{tabular}}
\caption[Threshold sensitivity]{Threshold sensitivity. {\small Each row re-estimates one result with one threshold changed and all others at their baseline values ($\delta=0.05$, contest window 0.30, treated and control cutoffs $-0.05$ and $-0.15$, entrant window 365 days, no minimum step). Panel A: two-state model of Table~\ref{tab:calib}. Panel B: quadratic lab-FE specification of Table~\ref{tab:escape}. Panel C: pooled event-study effect on listing any model, as in Table~\ref{tab:eventstudy}. Panels D and E: pooled shares of frontier progress across all ladders.}}\label{tab:grid}
\end{table}

%% file: tables/tab_power.tex
\begin{table}[tbp]\centering\footnotesize
\begin{tabular}{lcccc}
\toprule
\textbf{Data-generating process} & \textbf{Vuong, $n=22$} & \textbf{Top-20\%, $n=22$} & \textbf{Vuong, $n=278$} & \textbf{Top-20\%, $n=278$}\\
\midrule
Exponential (size) & 3 & 9 & 0 & 10 \\
Lognormal $\sigma=1$ & 30 & 21 & 95 & 75 \\
Lognormal $\sigma=1.5$ & 28 & 82 & 98 & 100 \\
Pareto $\alpha=3$ & 100 & 0 & 100 & 0 \\
Pareto $\alpha=2$ & 100 & 3 & 100 & 2 \\
Pareto $\alpha=1.5$ & 100 & 20 & 100 & 53 \\
\bottomrule
\end{tabular}
\caption[Power of the heavy-tail tests]{Power of the heavy-tail tests. {\small Rejection rates (percent, 300 simulations) of the two heavy-tail tests used in the paper: the Vuong test of the lognormal against the exponential at 5\% and the top-20\% share test against the exponential null at 10\%. $n=22$ matches the composite and $\theta$ ladders, $n=278$ the pooled advances. The first row gives the size.}}\label{tab:power}
\end{table}

%% file: tables/tab_irtchecks.tex
\begin{table}[tbp]\centering\scriptsize
\resizebox{\textwidth}{!}{%
\begin{tabular}{lccccccc}
\toprule
\textbf{Version of $\theta$} & \textbf{Corr.} & \textbf{Adv.} & \textbf{Rival (\%)} & \textbf{$g_\theta$} & \textbf{SD per log pt} & \textbf{Weibull} & \textbf{Vuong}\\
\midrule
baseline (whole-life scores) & 1.000 & 22 & 41 & 0.98 & 3.5 & 1.31 & 0.04 \\
first three months of scores only & 0.994 & 23 & 79 & 1.40 & 3.1 & 1.31 & $-$1.52 \\
evaluation bootstrap 2.5th percentile & --- & 15 & 34 & 0.80 & 2.6 & 0.92 & $-$3.93 \\
evaluation bootstrap 97.5th percentile & --- & 25 & 70 & 1.17 & 4.5 & 1.91 & 2.27 \\
\bottomrule
\end{tabular}}
\caption[Sensitivity of the capability scale]{Sensitivity of the capability scale. {\small Baseline: $\theta$ from each family's scores over its whole life. First three months: $\theta$ re-estimated from scores in the family's first three months of evaluation only, which removes look-ahead from later re-tests. Evaluation bootstrap: evaluations resampled with replacement (100 draws); percentiles of each statistic. Corr.: correlation with baseline $\theta$. SD per log pt: $\theta$ change per composite log point along composite advances.}}\label{tab:irtchecks}
\end{table}

%% file: tables/tab_accel.tex
\begin{table}[tbp]\centering\scriptsize
\resizebox{\textwidth}{!}{%
\begin{tabular}{lcccc}
\toprule
\textbf{Sample} & \textbf{Spells} & \textbf{IRR 2025} & \textbf{IRR 2026} & \textbf{IRR per contender}\\
\midrule
all ladders & 257 & 1.79 [1.18, 2.73] & 1.98 [1.30, 3.01] & --- \\
daily ladders with panels & 77 & 1.81 [1.13, 2.89] & 2.18 [1.16, 4.07] & --- \\
daily ladders with panels, + contenders & 77 & 1.87 [1.10, 3.20] & 2.49 [1.01, 6.12] & 0.928 \\
\midrule
\multicolumn{5}{l}{\emph{Entrants defined by first contention on the ladder (share of progress, \%)}}\\
Intelligence Index (composite) & 23 & baseline 0 & alternative 10 & rival 52 \\
Coding Index & 12 & baseline 0 & alternative 0 & rival 94 \\
Composite, open weights & 24 & baseline 36 & alternative 47 & rival 91 \\
Composite, closed weights & 23 & baseline 0 & alternative 10 & rival 52 \\
\bottomrule
\end{tabular}}
\caption[Acceleration of displacement and the definition of entrants]{Acceleration of displacement and the definition of entrants. {\small Upper panel: Poisson regressions of displacements on the calendar year in which the spell began, with ladder fixed effects and log exposure as offset; incidence-rate ratios relative to 2024 with 95\% intervals (clustered by ladder). The last row adds the number of contender labs (within 0.30 of the frontier) when the spell began. Lower panel: entrant share of progress when a lab counts as an entrant if it first came within 0.30 log points of the ladder's frontier less than 365 days before the advance.}}\label{tab:accel}
\end{table}

%% file: tables/tab_demand_alt.tex
\begin{table}[tbp]\centering\small
\begin{tabular}{lccc}
\toprule
\textbf{Weight} & \textbf{Advances} & \textbf{Daily ladders (\%)} & \textbf{Composite (\%)}\\
\midrule
Arriving family's token share (baseline) & 112 & 88 & 79 \\
Arriving lab's token share & 116 & 78 & 66 \\
Token share $\times$ list price & 109 & 82 & 66 \\
Family share, capped at 75th percentile & 112 & 84 & 73 \\
Family share, excluding coding-specialized families & 107 & 90 & 79 \\
Unweighted, excluding coding-specialized families & 112 & 81 & 56 \\
Unweighted (same advances) & 112 & 75 & 56 \\
\bottomrule
\end{tabular}
\caption[Rival share of frontier progress under alternative demand weights]{Rival share of frontier progress under alternative demand weights. {\small Advances on the daily ladders that arrived at least eight weeks before the end of full OpenRouter coverage. Weights are averages over the eight weeks after arrival of the share of all OpenRouter tokens; the family is matched through the AA--OpenRouter crosswalk on listed slugs, permaslugs and their undated bases, and the lab through the slug prefix. Coding-specialized families are those whose name contains Code, Coder, Codex or Devstral. Ladder shares are averaged with equal weights.}}\label{tab:demandalt}
\end{table}

%% file: tables/tab_versions.tex
\begin{table}[tbp]\centering\scriptsize
\resizebox{\textwidth}{!}{%
\begin{tabular}{lllll}
\toprule
\textbf{First capture} & \textbf{Index field} & \textbf{Median log change} & \textbf{Classification} & \textbf{Documented release}\\
\midrule
2024-04-11 & \texttt{quality\_index} $\to$ \texttt{quality\_index} & 0.096 & re-base &  \\
2024-05-15 & \texttt{quality\_index} $\to$ \texttt{quality\_index} & $-$0.040 & minor adjustment &  \\
2024-07-19 & \texttt{quality\_index} $\to$ \texttt{quality\_index\_aa} & $-$0.297 & re-base &  \\
2024-07-25 & \texttt{quality\_index\_aa} $\to$ \texttt{quality\_index\_aa} & $-$0.011 & minor adjustment &  \\
2024-07-30 & \texttt{quality\_index\_aa} $\to$ \texttt{quality\_index\_aa} & 0.010 & minor adjustment &  \\
2024-08-22 & \texttt{quality\_index\_aa} $\to$ \texttt{quality\_index\_aa} & $-$0.034 & minor adjustment &  \\
2025-02-16 & \texttt{quality\_index\_aa} $\to$ \texttt{intelligence\_index} & $-$0.659 & re-base &  \\
2025-08-05 & \texttt{intelligence\_index} $\to$ \texttt{intelligence\_index} & $-$0.235 & re-base &  \\
2025-09-04 & \texttt{intelligence\_index} $\to$ \texttt{intelligence\_index} & $-$0.112 & re-base &  \\
2026-01-07 & \texttt{intelligence\_index} $\to$ \texttt{intelligence\_index} & $-$0.614 & re-base & v4.0 (2026-01-06) \\
2026-03-31 & \texttt{intelligence\_index} $\to$ \texttt{intelligenceIndex} & 0.000 & field rename, no rescaling &  \\
2026-04-13 & \texttt{intelligenceIndex} $\to$ \texttt{intelligence\_index} & 0.000 & field rename, no rescaling &  \\
2026-04-14 & \texttt{intelligence\_index} $\to$ \texttt{intelligenceIndex} & 0.000 & field rename, no rescaling &  \\
2026-04-19 & \texttt{intelligenceIndex} $\to$ \texttt{intelligence\_index} & 0.000 & field rename, no rescaling &  \\
2026-04-20 & \texttt{intelligence\_index} $\to$ \texttt{intelligenceIndex} & 0.000 & field rename, no rescaling &  \\
2026-06-16 & \texttt{intelligenceIndex} $\to$ \texttt{intelligenceIndex} & $-$0.231 & re-base & v4.1 (2026-06-15) \\
2026-06-26 & \texttt{intelligenceIndex} $\to$ \texttt{intelligence\_index} & 0.000 & field rename, no rescaling &  \\
2026-06-27 & \texttt{intelligence\_index} $\to$ \texttt{intelligenceIndex} & 0.000 & field rename, no rescaling &  \\
2026-07-03 & \texttt{intelligenceIndex} $\to$ \texttt{intelligence\_index} & 0.000 & field rename, no rescaling &  \\
2026-07-04 & \texttt{intelligence\_index} $\to$ \texttt{intelligenceIndex} & 0.000 & field rename, no rescaling &  \\
2026-08-08 & \texttt{intelligenceIndex} $\to$ \texttt{intelligenceIndex} & 0.017 & minor adjustment & v4.1.1 (2026-08-06) \\
2026-09-05 & \texttt{intelligenceIndex} $\to$ \texttt{intelligenceIndex} & $-$0.220 & re-base & v4.2 (2026-09-04) \\
2026-09-08 & \texttt{intelligenceIndex} $\to$ \texttt{intelligenceIndex} & $-$0.162 & re-base & v4.3 (2026-09-07) \\
2026-09-20 & \texttt{intelligenceIndex} $\to$ \texttt{intelligenceIndex} & $-$0.013 & minor adjustment &  \\
2026-10-29 & \texttt{intelligenceIndex} $\to$ \texttt{intelligenceIndex} & $-$0.390 & re-base & v5.0 (2026-10-27) \\
\bottomrule
\end{tabular}}
\caption[Detected versions of the composite index and documented releases]{Detected versions of the composite index and documented releases. {\small Breaks detected by the rule of Appendix~\ref{app:construction}. Median log change: median change of the log score of models scored in both captures. Field renames with no change in any score are harmless. Documented releases are the index versions announced by Artificial Analysis within a week before the break \citep{Decoder2026,AAversions2026}; the public changelog does not cover 2024--2025.}}\label{tab:versions}
\end{table}

%% file: tables/tab_budget.tex
\begin{table}[tbp]\centering\footnotesize
\begin{tabular}{lcccccc}
\toprule
\textbf{Scoring of a family} & \textbf{Families} & \textbf{Adv.} & \textbf{Rival (\%)} & \textbf{Displ./yr} & \textbf{Weibull} & \textbf{Vuong}\\
\midrule
Best variant (baseline) & 542 & 23 & 52 & 4.9 & 1.12 & $-$3.39 \\
Lowest-scoring variant & 542 & 17 & 51 & 3.9 & 1.25 & $-$4.34 \\
Non-reasoning variants only & 283 & 10 & 83 & 5.2 & 1.74 & $-$0.65 \\
Cost window: best variant & 491 & 17 & 55 & 6.3 & 0.90 & $-$1.82 \\
Cost window: variants at or below median cost & 288 & 17 & 92 & 10.1 & 1.04 & $-$1.29 \\
\bottomrule
\end{tabular}
\caption[The composite ladder under standardized reasoning budgets]{The composite ladder under standardized reasoning budgets. {\small Composite ladder on the same index versions as the baseline; families counts the model families with a measured composite score (fewer than all families, some of which appear only on other ladders). Best variant: each family scored by its best reasoning-effort or serving variant in each capture (baseline). Lowest-scoring variant: by its weakest variant, the lowest budget offered. Non-reasoning: variants AA flags as non-reasoning. Cost window: the 441 captures from April 2025 on in which at least half of the listed models have a reported cost of running the index (total cost, or cost per task where the total is not reported); the last row keeps variants at or below the capture's median cost. Vuong: lognormal against exponential steps (negative favors the exponential).}}\label{tab:budget}
\end{table}

%% file: tables/tab_pricebins.tex
\begin{table}[tbp]\centering\footnotesize
\begin{tabular}{lccccc}
\toprule
\textbf{Ladder} & \textbf{Adv.} & \textbf{Rival (\%)} & \textbf{Top-lab adv. (\%)} & \textbf{Top lab close (\%)} & \textbf{Any top lab close (\%)}\\
\midrule
Composite (reference) & 23 & 52 & 100 & 64 & 100 \\
Open weights & 24 & 89 & 0 & 4 & 15 \\
Price $\le$ \$0.25 & 16 & 91 & 38 & 15 & 52 \\
Price $\le$ \$1 & 24 & 89 & 21 & 25 & 70 \\
Price $\le$ \$4 & 27 & 91 & 56 & 42 & 97 \\
Price $\le$ \$16 & 21 & 71 & 95 & 60 & 100 \\
Price (\$0.25, \$1] & 23 & 82 & 22 & 20 & 60 \\
Price (\$1, \$4] & 26 & 92 & 50 & 37 & 82 \\
Price (\$4, \$16] & 16 & 72 & 100 & 50 & 100 \\
\bottomrule
\end{tabular}
\caption[Stratified ladders: non-nested price bins and the participation of the top labs]{Stratified ladders: non-nested price bins and the participation of the top labs. {\small Price: median blended list price (USD per million tokens, 3:1 input to output) over a model's first 30 days. The bin $\le$ \$0.25 is the same in both definitions. Top labs: OpenAI, Google, Anthropic and xAI, the labs that have held the composite frontier. Top-lab adv.: share of the ladder's advances made by them. Top lab close: share of weeks in which a top lab has a model within 0.10 log points of the ladder's frontier, averaged over the four labs; any top lab close: share of weeks in which at least one does.}}\label{tab:pricebins}
\end{table}

%% file: tables/tab_margins.tex
\begin{table}[tbp]\centering\footnotesize
\begin{tabular}{lccc}
\toprule
 & \textbf{Effect (pp)} & \textbf{Upper 95\% bound} & \textbf{Baseline (\%)}\\
\midrule
Real overtakes, neck-and-neck labs & $-$1.4 (0.8) & 0.3 & 3.3 \\
Placebo weeks, neck-and-neck labs & $-$0.4 (0.6) & 0.8 & 3.1 \\
Real overtakes, displaced leader & $-$0.8 (1.6) & 2.2 & 2.1 \\
\midrule
\multicolumn{4}{l}{\emph{Leader-weeks: lead shrank by more than 0.02 over four weeks, still leading}} \\
Moves the frontier & 4.7 (2.0) & 8.7 & 4.4 \\
Lists any model & 11.4 (5.6) & 22.4 & 18.0 \\
\bottomrule
\end{tabular}
\caption[A fast margin and the leader's response to being approached]{A fast margin and the leader's response to being approached. {\small Upper panel: weekly probability that the lab cuts the blended list price of one of its existing closed-weights variants by more than 5\% (33 lab-weeks with a cut), treated relative to control labs in weeks 0--8 after the event relative to weeks $-8$ to $-5$, from the stacked design of Table~\ref{tab:eventstudy}; standard errors clustered by lab. Lower panel: lab-weeks in which the lab leads a daily ladder now and four weeks earlier (278 lab-weeks, 73 with a shrunk lead); linear probability models with an indicator for a clear lead, lab-by-ladder and quarter-by-ladder fixed effects, standard errors clustered by lab.}}\label{tab:margins}
\end{table}

%% file: tables/tab_holdback.tex
\begin{table}[tbp]\centering\footnotesize
\begin{tabular}{lcc}
\toprule
 & \textbf{Effect (pp)} & \textbf{Baseline (\%)}\\
\midrule
\multicolumn{3}{l}{\emph{(1) Leader's response, weeks 1--8, relative to rival releases that pose no threat}} \\
Near miss (42 events): moves the frontier & $-$2.2 (1.6) & 5.0 \\
Overtaken (71 events): moves the frontier & 0.3 (0.6) & 5.0 \\
Near miss: lists any model & $-$1.1 (3.8) & 14.3 \\
\quad near-miss threshold 0.01 (58 events) & $-$0.7 (0.9) & \\
\quad near-miss threshold 0.02 (42 events) & $-$2.2 (1.6) & \\
\quad near-miss threshold 0.03 (31 events) & $-$3.1 (1.6) & \\
\quad near-miss threshold 0.04 (22 events) & $-$1.3 (1.9) & \\
\midrule
\multicolumn{3}{l}{\emph{(2) Same lab and week: moves the frontier of a ladder on which its lead shrank}} \\
Lab-by-week FE (292 lab-ladder-weeks) & 9.4 (3.9) & 0.9 \\
\quad + age of the lab's best model (292 lab-ladder-weeks) & 9.3 (3.9) & 0.9 \\
\quad lab-weeks where the threat differs (78 lab-ladder-weeks) & 9.2 (4.0) & 0.0 \\
\midrule
\multicolumn{3}{l}{\emph{(3) Overtaken labs that had not listed a model for over eight weeks}} \\
Lists any model (15 lab-events) & 3.9 (3.4) & \\
Moves the frontier (15 lab-events) & 0.1 (1.2) & \\
\bottomrule
\end{tabular}
\caption[Do leaders hold models back until a rival closes in?]{Do leaders hold models back until a rival closes in? {\small Weekly panels of eight daily ladders (composite, coding, math, open weights, four price tiers). (1) Events: weeks in which the leader lists nothing and another lab lists a model; near miss: the leader's lead falls by more than 0.02 log points (other thresholds below) without an overtake; no threat: it changes by less than 0.005. Event and ladder-by-relative-week fixed effects; the event week is dropped. (2) Lab-weeks in which a lab leads two or more ladders now and four weeks earlier on the same index version; indicator for a lead that shrank by more than 0.02, with a clear-lead indicator; 5 of the 7 advances in this sample are on threatened ladders, from 3 OpenAI releases. (3) Split of the stacked overtake design of Table~\ref{tab:eventstudy}. Standard errors clustered by lab.}}\label{tab:holdback}
\end{table}

%% file: sections/appendix_results.tex
\section{Additional Results}\label{app:more}

\subsection{Turnover and Rival Advances}

\begin{figure}[tbp]\centering
\includegraphics[width=\textwidth]{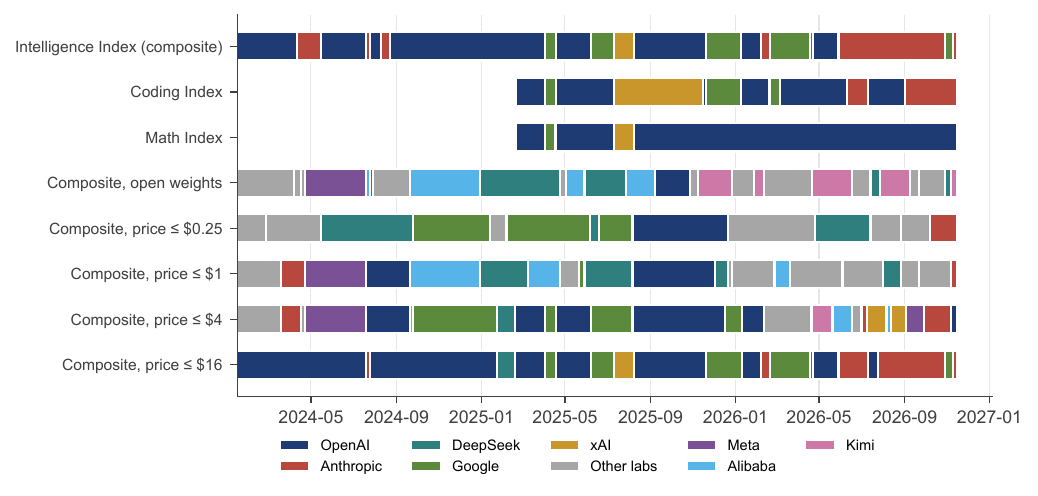}
\caption[Who holds the frontier: leadership spells on the daily ladders]{Who holds the frontier: leadership spells on the daily ladders. {\small Each bar is a spell during which one lab holds the frontier of the ladder. Colors identify labs; gray bars are all other labs.}}\label{fig:spells}
\end{figure}

\paragraph{Tenure.} Figure~\ref{fig:spells} shows who held the frontier of each daily ladder and for how long. The median completed composite spell lasts \cdMedianSpell{} days, and component evaluations, observed monthly, turn over more slowly (\evalRate{} displacements a year), partly because monthly sampling merges short spells. Counting spells ended by index re-bases as displacements (Table~\ref{tab:tenure}) brackets the rate from above.

\paragraph{The trend in turnover.} On the daily ladders, spells that began in 2024 ended at \rateTwoFour{} displacements a year (mean tenure \tenTwoFour{} days), those that began in 2025 at \rateTwoFive{} (\tenTwoFive{} days), and those that began in 2026 at \rateTwoSix{} (\tenTwoSix{} days). In a Poisson regression of displacements on spell-start year with ladder fixed effects and log exposure, the 2026 rate is \irrSix{} times the 2024 rate (CI \irrSixLo--\irrSixHi, Table~\ref{tab:accel}), and \irrSixCont{} with the number of contender labs controlled. The rise, however, does not survive two checks. Dropping the spells that start or end within eight weeks after a version break leaves \irrNoBrkN{} of \nSpells{} spells and a ratio of \irrNoBrk{} (CI \irrNoBrkLo--\irrNoBrkHi). The selection is heavy, since most 2026 spells are close to some break. Controlling for the log number of arrivals on the ladder in the spell's starting year gives \irrArr{} (CI \irrArrLo--\irrArrHi).

\paragraph{Aggregation and demand weights.} Equal ladder weights give a three-advance evaluation the same weight as the composite, and five ladders are nested in or identical to the composite. Table~\ref{tab:aggregation} recomputes the rival share: \aggAdv{} percent weighting ladders by advances, \aggRE{} percent as a random-effects mean (s.e.\ \aggRESe{}), and \aggNN{} percent and \aggNNAdv{} percent on the \aggNNLadders{} non-nested ladders. The lower panel weights each advance on the daily ladders by the arriving family's share of OpenRouter tokens in its first eight weeks. Rival advances come from models with more demand (\dwWSteal{} percent of tokens on average) than own improvements (\dwWOwn{} percent), and weighting raises the rival share from \dwUnwDaily{} percent to \dwDaily{} percent. OpenRouter carries little of the traffic of the largest closed labs, so these weights are not used for any headline number; alternative weights give \daltMin{} percent to \daltMax{} percent (Table~\ref{tab:demandalt}).

\input{\tabpath/tab_aggregation}

\paragraph{Entrants and timing.} With a 365-day window from a lab's first release, labs such as DeepSeek or Kimi count as established on most ladders. Defining entry instead as a lab's first approach to within 0.30 log points of a ladder's frontier raises the entrant share to \entAltOpen{} percent on the open-weights ladder and \entAltComp{} percent on the composite without changing the total rival share. Re-expressing steps on the latest version's scale changes the rival shares by up to six points (\shStealChainAll{} percent across ladders, \shStealChainComp{} percent on the composite).

\paragraph{Crowding and participation.} Neither the number of rivals within one or two median steps of the frontier nor the number of labs with any model on the ladder (\labsB{} points per ten labs, s.e.\ \labsSe{}) predicts a rival advance within ladders, and controlling for either leaves the gap between the tiers at about \tierGapLabs{} points (Table~\ref{tab:tiers}). Defining the price tiers as non-nested bins leaves the rival share between \binRivalLo{} percent and \binRivalHi{} percent in the bins up to \$4, and \binTopRival{} percent in the most expensive bin, where the top labs make every advance (Table~\ref{tab:pricebins}). A given top lab has a model within 0.10 log points of the frontier of the non-nested bins up to \$4 in \partBinLo--\partBinHi{} percent of weeks. Even the top labs' advances on the stratified ladders are mostly rival advances (\tlStratRivTop{} percent), because they rarely hold those frontiers for long.

\begin{figure}[tbp]\centering
\includegraphics[width=0.85\textwidth]{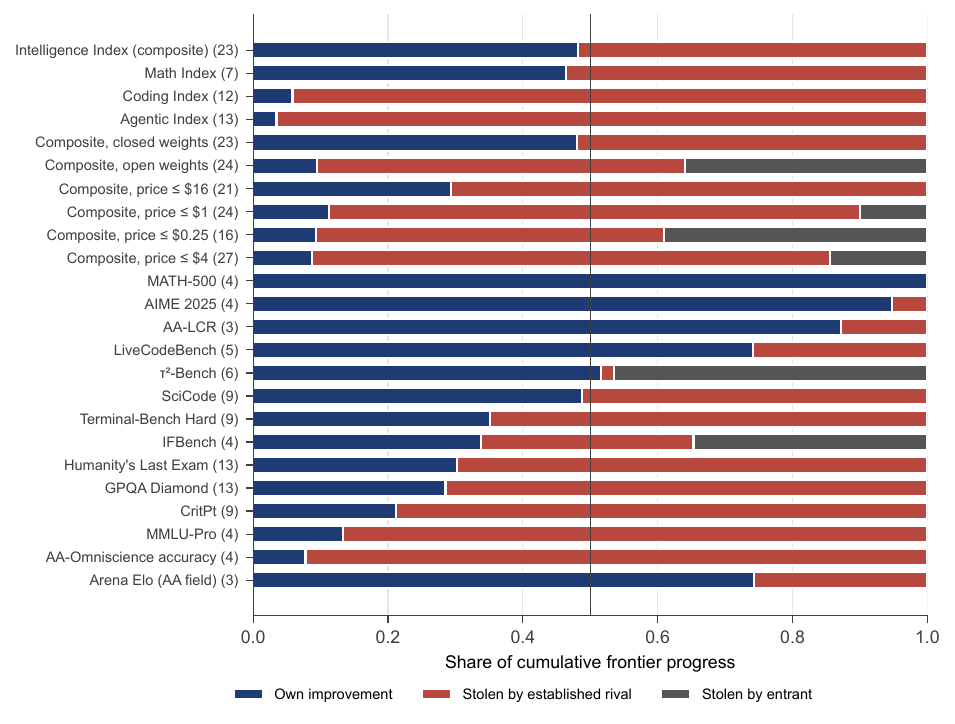}
\caption[Who moves the frontier, ladder by ladder]{Who moves the frontier, ladder by ladder. {\small Share of each ladder's cumulative frontier progress contributed by own improvements of the frontier lab, by established rivals and by entrants. The number of advances is in parentheses.}}\label{fig:decomp}
\end{figure}

\subsection{Responses to Overtakes}

\begin{figure}[tbp]\centering
\includegraphics[width=\textwidth]{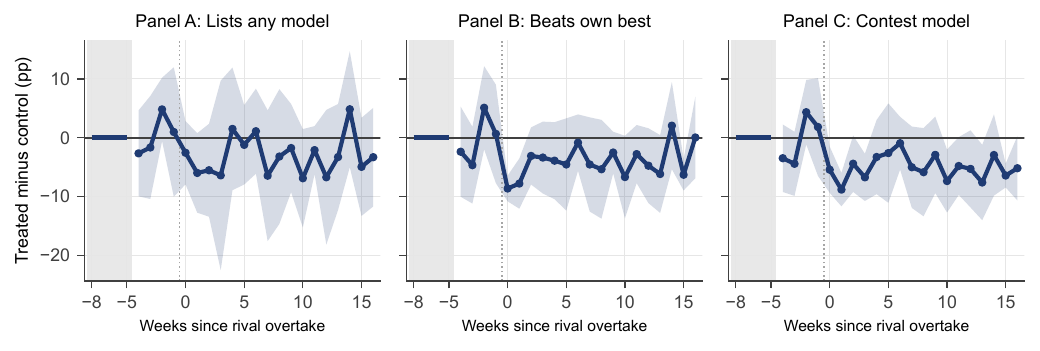}
\caption[Response of neck-and-neck labs to a rival overtake]{Response of neck-and-neck labs to a rival overtake. {\small Event-time coefficients $\beta_\tau$ (percentage points) from the stacked event study of Table~\ref{tab:eventstudy}, estimated relative to the average of weeks $-8$ to $-5$ (shaded), the reference period of the pooled estimates, with 95 percent confidence bands. Lab-by-event and event-by-week fixed effects; standard errors clustered by lab.}}\label{fig:eventstudy}
\end{figure}

\paragraph{Dynamics.} Figure~\ref{fig:eventstudy} shows the week-by-week coefficients behind the pooled estimates of Table~\ref{tab:eventstudy}, with the same reference period. Of the \esDynN{} post-event coefficients (weeks 0--16, three outcomes), \esDynNeg{} are negative and \esDynSigPos{} are significantly positive at the 5 percent level.

\paragraph{Placebo details.} Treated labs also beat their own best less often after an overtake (\esImpPp{} points, s.e.\ \esImpSePp{}) and list fewer contest models (\esConPp{}, s.e.\ \esConSePp{}), and the estimates stay negative in weeks 9--16. In the placebo, contest models change by \plCon{} points (s.e.\ \plConSe{}) against \plConReal{} after real overtakes; contest models are mechanically harder to reach after an overtake, because the frontier against which they are measured has just moved up. In \plDraws{} placebo samples with as many weeks per ladder as there are real overtakes, the share of draws at or below the real estimate is \plRelP{} for any listing, \plImpP{} for beating the own best and \plConP{} for contest models. Restricting the placebo to the \plClWeeks{} weeks after which the ladder saw no advance for eight weeks gives \plClImp{} points for beating the own best (s.e.\ \plClImpSe{}) and \plClCon{} for contest models (s.e.\ \plClConSe{}). In placebo weeks too, \plSelTreat{} percent of treated and \plSelCtrl{} percent of control lab-events had just listed a model. Controlling directly for the time since the lab's last listing does not remove the decline (\esPcRelPp{} points, s.e.\ \esPcRelSePp{}), because the cycle is longer and more variable than a few indicators capture.

\paragraph{Follow-on releases and prices.} In the lab-week panels, another lab's advance in the previous four weeks changes a lab's weekly listing probability by \foRel{} points (s.e.\ \foRelSe{}, baseline \foRelBase{} percent), and by \foNeck{} more for neck-and-neck labs (s.e.\ \foNeckSe{}). At the level of the ladder, an advance in the previous four weeks changes the probability of another advance by \foAdv{} points (s.e.\ \foAdvSe{}, baseline \foAdvBase{} percent), so advances are spaced out rather than clustered. In the price test, the placebo estimate is \pcPl{} points (s.e.\ \pcPlSe{}) and the displaced-leader estimate \pcLead{} (s.e.\ \pcLeadSe{}).

\paragraph{Leaders far ahead.} On the composite, the leader's hazard of improving on itself falls with its lead (slope \leadSlope{}, s.e.\ \leadSlopeSe{}), and in the \nClearLeadWeeks{} lab-weeks with a lead above 0.05 the leader never moved the frontier, against \pAdvNeckLead{} percent a week for a neck-and-neck leader. Clear leaders had listed a model in the previous four weeks about as often as neck-and-neck leaders (\coRecentClear{} percent against \coRecentNeck{} percent), and clear-lead weeks are no more common shortly after a version break (\coBrkClear{} percent against \coBrkAll{} percent of all lab-weeks), so neither the product cycle nor re-bases explain the pattern. At the generous upper bound of the calibration the model implies a decline of \coastHi{} percent, still short of the near-complete halt on the composite.

\paragraph{Do leaders hold models back?} Table~\ref{tab:holdback} reports three designs. (1) Relative to \hbNNone{} rival releases that leave the lead unchanged, \hbNNear{} near misses that cut it by more than 0.02 without overtaking do not raise the leader's probability of moving the frontier in the following eight weeks (\hbNearAdv{} points, s.e.\ \hbNearAdvSe{}; baseline \hbBase{} percent) or of listing a model (\hbNearRel{}, s.e.\ \hbNearRelSe{}), and across thresholds of 0.01 to 0.04 the estimate ranges from \hbGridLo{} to \hbGridHi{} points. In levels, by contrast, a lead that shrank over four weeks goes with a higher probability of moving the frontier (\thrAdv{} points, s.e.\ \thrAdvSe{}; Table~\ref{tab:margins}). (2) Within lab-weeks in which a lab leads several ladders, its new model is more likely to move a threatened ladder (\hbCross{} points, s.e.\ \hbCrossSe{}, with the age of the lab's best model controlled), but the estimate rests on \hbCrossAdvThr{} advances from \hbCrossEp{} OpenAI episodes. (3) Overtaken labs that had not released for more than eight weeks do not respond (\hbStockRel{} points, s.e.\ \hbStockRelSe{}, \hbStockN{} lab-events). Since leaders almost never moved the frontier from a clear lead, the size of steps that follow a clear lead cannot be examined. Strategic release timing is consistent with a few prominent episodes but is not established.

\subsection{Robustness Details}

\begin{figure}[tbp]\centering
\includegraphics[width=\textwidth]{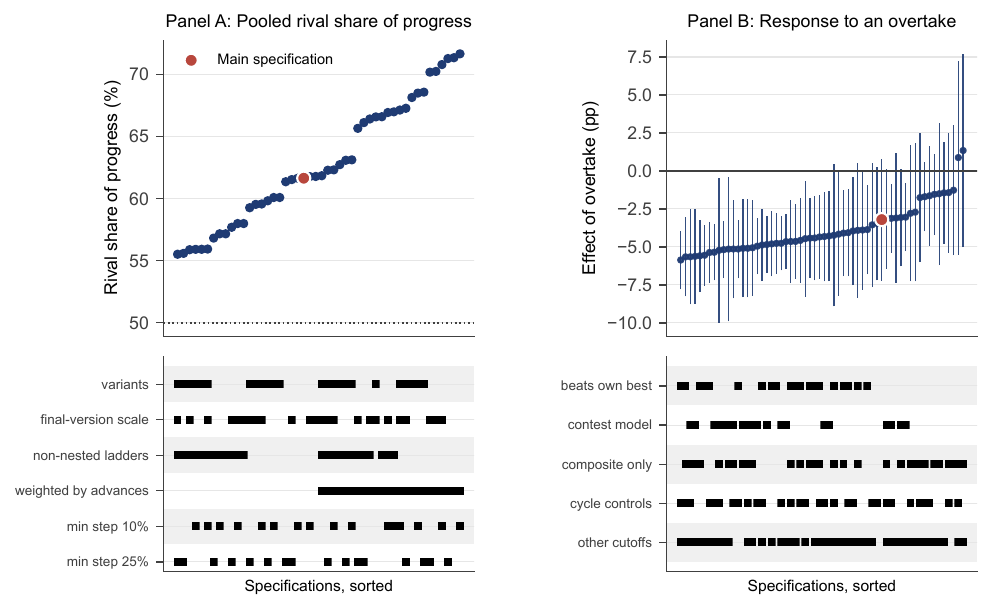}
\caption[Specification curves for the pooled rival share and the event study]{Specification curves for the pooled rival share and the event study. {\small Left: pooled share of frontier progress from rival advances under \specN{} combinations of analysis choices, sorted; the squares below mark the non-baseline choice in each specification. Right: effect of a rival overtake on neck-and-neck labs in weeks 0--8 (relative to weeks $-8$ to $-5$) under \specEvN{} combinations, with 95 percent confidence intervals. The main specification is highlighted.}}\label{fig:spec}
\end{figure}

\paragraph{Specification curves.} Figure~\ref{fig:spec} shows the main specifications among the alternatives. For the pooled rival share, the \specN{} specifications combine model families or variants; steps on the version in force or the final version; all ladders or non-nested ones; equal or advance weights; and a minimum step of zero, 10 percent or 25 percent of the ladder mean. Every specification exceeds one half (median \specMed{} percent), and the main one ranks \specRank{} of \specN{}. For the event study, the \specEvN{} specifications combine three outcomes, four ladders or the composite alone, five treated and control cutoffs, and product-cycle controls or none; \specEvHiTwo{} have a 95 percent upper bound above two percentage points.

\paragraph{Units, timing and external ladders.} Tables~\ref{tab:units} and~\ref{tab:robust} report the checks. Treating variants as separate models adds own improvements, since a lab's later-listed high-effort setting overtakes its own earlier one; the rival share falls to \shStealAllVar{} percent across ladders and \shStealCompVar{} percent on the composite. Re-timing composite arrivals by official release dates or first OpenRouter availability raises the composite's rival share to about \stealEarl{} percent and makes step shapes slightly less regular (Weibull shapes \weibRel{} to \weibOrf{}), but the Vuong test never favors the lognormal. The LMArena ladders are reconstructed from \LMArenaPublishes{} and \WebdevPublishes{} dated public releases \citep{Chiang2024,LMArena2026}; with the Epoch Capabilities Index \citep{EpochECI2026}, they show displacement rates of \rateArena{}, \rateWebdev{} and \rateEci{} a year.

\paragraph{Agreement with other measures of the frontier.} Each day, the lab leading the AA composite is compared with the lab leading the LMArena text leaderboard (from \agrTextCh{} AA leadership changes in the overlap) and the Epoch Capabilities Index. They agree on \agrText{} percent and \agrEci{} percent of days, against \agrTextExp{} percent and \agrEciExp{} percent if the two leaders were drawn independently from their own frequencies. Of the AA leadership changes, \agrTextConf{} percent and \agrEciConf{} percent see the same lab lead the other measure at some point between a month before and two months after. The AA Coding Index and the LMArena WebDev leaderboard, by contrast, agree on \agrWeb{} percent of days against \agrWebExp{} percent by chance: on web development by human preference one lab has led almost throughout, while the coding benchmarks have changed hands. Composite measures of the frontier agree; capability-specific ones need not.

\paragraph{Chaining and thresholds.} Resampling the overlap models in every version link (200 draws) leaves the number of composite advances between \cbAdvLo{} and \cbAdvHi{} and the own-improvement share between \cbIntLo{} percent and \cbIntHi{} percent. Table~\ref{tab:grid} varies the leveled cutoff in the calibration, the contest window and event-study cutoffs, the entrant window and the minimum step; no conclusion changes.

\paragraph{Reasoning budget.} Table~\ref{tab:budget} rebuilds the composite with standardized budgets. Scoring every family by its weakest variant leaves \budLowAdv{} advances, \budSurvive{} percent of the baseline advances among them, a rival share of \budLowRival{} percent and a Vuong statistic of \budLowVuong{}. The frontier of non-reasoning variants has \budNonRAdv{} advances and a rival share of \budNonRRival{} percent. AA reports what it costs to run the index only from \budCostFrom{}; on the \budCostCaps{} captures with cost data for at least half of the models, the frontier of variants at or below the median cost has a rival share of \budCwCapRival{} percent and \budCwCapRate{} displacements a year, against \budCwBestRival{} percent and \budCwBestRate{} for the unrestricted frontier on the same captures.

\paragraph{Auditing the construction.} The rule of Appendix~\ref{app:construction} finds \nCompBreaks{} breaks in the composite (Table~\ref{tab:versions}): \vbRename{} renames of the index field with no change in any score, \vbRebase{} re-bases and \vbMinor{} minor adjustments. AA documents its index versions publicly only from 2026 \citep{Decoder2026,AAversions2026}; all \vbDoc{} documented releases in that year are detected within two days, and breaks in 2024--2025 could not be checked against a changelog. A hand check of a random sample of \famAuditN{} families that combine differently named listings found \famCorrect{} correct, \famPreview{} that combine a preview with the general release by design, \famAmbig{} ambiguous and \famError{} wrong (``Kimi K2 Thinking'', a separate release, merged into Kimi K2); a search found two more cases of the same pattern, and the rule now keeps a trailing ``Thinking''. The median lag from official release to the first measured score fell from \lagTwoFour{} days for models released in 2024 to \lagTwoSix{} in 2026, and frontier-advancing models are scored especially fast (median \lagRival{} days for rival advances, \lagOwn{} for own improvements). On the component evaluations, rivals supply \newEvYoung{} percent of advances in an evaluation's first six months and \newEvOld{} percent later, a difference that is not statistically significant (\newEvB{} points, s.e.\ \newEvSe{}).

%% file: tables/tab_aggregation.tex
\begin{table}[tbp]\centering\small
\begin{tabular}{lccc}
\toprule
\textbf{Aggregation} & \textbf{Ladders} & \textbf{Advances} & \textbf{Rival share (\%)}\\
\midrule
All ladders, equal weights (baseline) & 24 & 280 & 62 \\
All ladders, weighted by advances & 24 & 280 & 71 \\
All ladders, random-effects mean & 24 & 280 & 63 (12) \\
Non-nested ladders, equal weights & 19 & 169 & 57 \\
Non-nested ladders, weighted by advances & 19 & 169 & 67 \\
Non-nested ladders, random-effects mean & 19 & 169 & 58 \\
\midrule
Daily ladders, unweighted (matched advances) & 9 & 112 & 75 \\
Daily ladders, OpenRouter-demand-weighted & 9 & 112 & 88 \\
Composite, unweighted (matched advances) & 1 & 14 & 56 \\
Composite, OpenRouter-demand-weighted & 1 & 14 & 79 \\
\bottomrule
\end{tabular}
\caption[The rival share under alternative aggregations and demand weights]{The rival share under alternative aggregations and demand weights. {\small Upper panel: share of frontier progress from external and entrant advances. Non-nested ladders drop the closed-weights ladder (identical to the composite) and the four price tiers (nested in the composite). Random-effects mean: DerSimonian--Laird with within-ladder bootstrap variances (standard error in parentheses). Lower panel: advances on the daily ladders that arrived at least eight weeks before the end of full OpenRouter coverage and whose family is matched to OpenRouter; each advance is weighted by the arriving family's average share of OpenRouter tokens in its first eight weeks (mean weight 3.6\% for rival advances, 1.1\% for own improvements).}}\label{tab:aggregation}
\end{table}

%% file: sections/calibration.tex
\section{How Much Growth Comes from Creative Destruction?}\label{sec:calib}

This section turns the measured rates into growth accounting. It differs from the model of Section~\ref{sec:model} in purpose: that model explains \emph{why} rates depend little on position, while the accounting here takes the rates as given and asks how much growth each kind of advance contributes. Because the rates are reduced-form, the counterfactuals below should be read as accounting statements rather than as predictions of how labs would behave under a different policy.

\subsection{Klette--Kortum Accounting}

Equation~\eqref{eq:kk} decomposes each ladder's growth into the arrival rates of own improvements ($z$) and of stolen advances ($\tau$), times their mean steps. Appendix Table~\ref{tab:lines} reports the ingredients for every ladder. The median ladder sees \kkZ{} own improvements and \kkTau{} stolen advances a year, a ratio $\tau/z$ of \kkTauZ{}. Steps of the two kinds are of similar size (Section~\ref{sec:steps}), so the creative-destruction share of growth is governed by the arrival rates. Averaged over ladders it is \kkShareMean{} percent (median \kkShareMedian{} percent). In the language of \citet{GHK2019}, AI frontier growth is mainly creative destruction by incumbents (established rival labs), with a modest role for entrants and a minority role for own-product improvement.

\subsection{A Two-State Step-by-Step Model}

The accounting treats arrival rates as fixed. In step-by-step models, however, the rates depend on the state of competition, and the state depends on the rates. To capture this feedback we calibrate a two-state Markov version of \citet{AHHV2001} on the composite. The frontier is \emph{leveled} in a week if the leading lab is ahead of the runner-up by at most 0.05 log points (about one median step), and \emph{unleveled} otherwise. In each state, three events can occur: the leader advances the frontier, a follower advances it (a rival advance), or a follower catches up to within 0.05 without moving the frontier. We measure the weekly probability of each event by state, the mean step it brings, and the state it leads to (Table~\ref{tab:calib}, upper panel). Growth in the model is
\begin{equation}
g = \sum_{s\in\{0,1\}} \mu_s \left[ r_{s}^{L}\, \bar\Delta^{L}_{s} + r_{s}^{F}\, \bar\Delta^{F}_{s} \right],
\end{equation}
where $\mu$ is the stationary distribution of the cause-specific Markov chain, $r^L_s$ and $r^F_s$ are the leader and follower advance rates and $\bar\Delta$ the mean steps. At the measured rates the model's stationary growth is \gModel{} log points a year, close to the observed \gObs{}, with the frontier leveled \muLev{} percent of the time (block-bootstrap CI \muLevLo--\muLevHi). Rival advances supply \cdShareModel{} percent of growth (CI \cdShareModelLo--\cdShareModelHi).

\input{\tabpath/tab_calib}

The rates show the step-by-step mechanism directly. When the frontier is leveled, the leader advances at \rLeadLev{} and followers at \rFolLev{} times a year. Once the leader is clearly ahead, it does not advance at all in the \nWeeksUnlev{} unleveled weeks. Followers keep advancing (\rFolUnlev{} a year) and catching up (\rCatch{} a year), and either event returns the industry to the leveled state, where the leader is again active.

\subsection{Counterfactuals}

\begin{figure}[tbp]\centering
\includegraphics[width=0.85\textwidth]{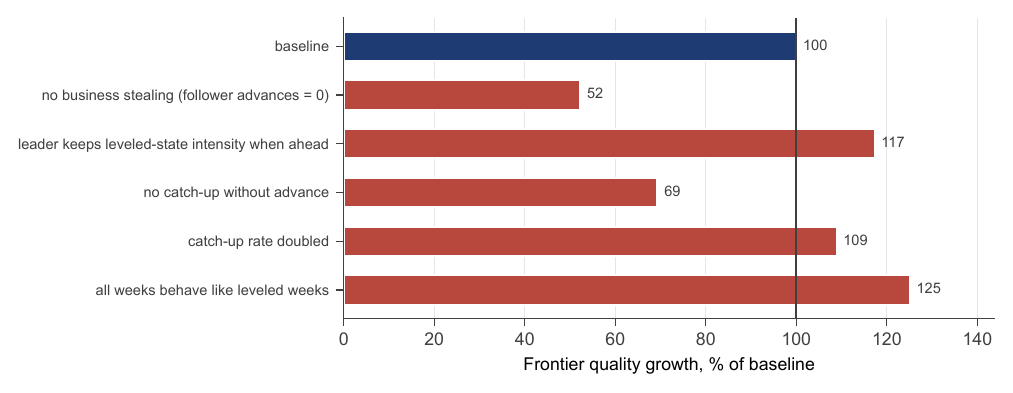}
\caption[Counterfactual frontier growth in the calibrated step-by-step model]{Counterfactual frontier growth in the calibrated step-by-step model. {\small Stationary growth of the composite frontier implied by the two-state model of Table~\ref{tab:calib}, in percent of baseline growth, when cause-specific rates are changed as labeled.}}\label{fig:cf}
\end{figure}

Figure~\ref{fig:cf} and the lower panel of Table~\ref{tab:calib} change one rate at a time.

\emph{No rival advances.} If followers could never take the frontier, growth would fall to \cfNoSteal{} percent of its baseline (CI \cfNoStealLo--\cfNoStealHi{} percent). Leader advances rise slightly, because without leapfrogs the frontier spends more time leveled, but this offsets only a small part of the lost stolen advances. This number should be read as accounting rather than as a policy counterfactual. It is close to the composite's measured rival share by construction, because the rates are reduced-form primitives that do not respond to the change, and Section~\ref{sec:destruction} shows that the composite split is itself imprecise. Rivalry also makes leaders work, and that channel is the subject of the next two counterfactuals.

\emph{No slack by leaders.} If the leader kept innovating when ahead at the intensity it shows when the race is tied, growth would be \cfNoSlack{} percent higher. The Schumpeterian disincentive of a lead is a quantitatively important drag on the calibrated process.

\emph{Catch-up.} Shutting down catch-up without an advance would cut growth by \cfNoCatch{} percent, because the frontier would remain unleveled (leveled share \cfNoCatchMu{} percent) and leaders would coast. Doubling the catch-up rate would raise growth by \cfCatchTwo{} percent. In the model, anything that keeps followers within a step of the leader sustains growth by keeping the race tied, which is the mechanism through which imitation raises growth in \citet{AHHV2001}. The data do not identify which channels of diffusion do this.

The model is deliberately minimal. It has two states, takes the arrival rates as primitives rather than as optimal choices, and has a single ladder with \nCompAdv{} advances, so the bootstrap intervals are wide. The no-rival-advance counterfactual is, however, insensitive to where the leveled state is cut: for cutoffs from 0.025 to 0.10 log points it ranges from \gridNoStealLo{} percent to \gridNoStealHi{} percent of baseline growth (Appendix Table~\ref{tab:grid}). A structural version would make the rates optimal responses to profit flows by state. Section~\ref{sec:demand} suggests those flows rise smoothly with proximity to the frontier rather than jumping at first place. The model's value lies in the signs and rough magnitudes: rival advances account for about half of frontier growth, leaders' slack is quantitatively important, and anything that keeps followers within one step of the leader raises growth.

%% file: tables/tab_calib.tex
\begin{table}[tbp]\centering\scriptsize
\resizebox{\textwidth}{!}{%
\begin{tabular}{llcccc}
\toprule
\textbf{State} & \textbf{Event} & \textbf{Weeks} & \textbf{Rate per year} & \textbf{Mean step} & \textbf{To leveled (\%)}\\
\midrule
Leveled (lead $\le 0.05$) & follower advance & 10 & 5.49 & 0.034 & 70 \\
Leveled (lead $\le 0.05$) & leader advance & 9 & 4.94 & 0.040 & 67 \\
Unleveled (lead $>0.05$) & catch-up & 6 & 6.81 & --- & 100 \\
Unleveled (lead $>0.05$) & follower advance & 3 & 3.40 & 0.028 & 67 \\
Unleveled (lead $>0.05$) & leader advance & 0 & 0.00 & --- & --- \\
\midrule
\multicolumn{6}{l}{\emph{Counterfactuals (stationary distribution and growth)}}\\
Scenario & & Leveled share & Growth (log pts/yr) & Rel.\ to baseline & Rival share \\
\midrule
baseline & & 73 & 0.306 & 100 & 52 \\
no business stealing (follower advances = 0) & & 81 & 0.160 & 52 & 0 \\
leader keeps leveled-state intensity when ahead & & 73 & 0.359 & 117 & 45 \\
no catch-up without advance & & 41 & 0.212 & 69 & 62 \\
catch-up rate doubled & & 83 & 0.334 & 109 & 51 \\
all weeks behave like leveled weeks & & 76 & 0.383 & 125 & 48 \\
\bottomrule
\end{tabular}}
\caption[A two-state step-by-step model calibrated to the composite ladder]{A two-state step-by-step model calibrated to the composite ladder. {\small Upper panel: cause-specific weekly transition rates of the composite ladder, by state. The state is leveled when the frontier lab leads the runner-up lab by at most 0.05 log points. Leader (follower) advance: the frontier lab (another lab) moves the frontier. Catch-up: the runner-up closes to within 0.05 without moving the frontier. Weeks spanning an index re-base without an advance are excluded from the transition counts. Lower panel: growth implied by the stationary distribution of the Markov chain when cause-specific rates are changed as described. Baseline growth equals observed within-version growth by construction. Block-bootstrap (8-week blocks, 500 draws) 95\% intervals: growth [0.19, 0.39], rival share [27, 85]\%, growth without rival advances relative to baseline [17, 78]\%.}}\label{tab:calib}
\end{table}